\documentclass[10pt]{article}
\usepackage{graphicx}
\usepackage{setspace}
\usepackage{mathrsfs}
\usepackage{float}
\usepackage{color,xcolor}
\usepackage{soul}
\usepackage{tcolorbox}
\usepackage{multicol}
\usepackage{amsmath}
\numberwithin{equation}{section}
\usepackage{amsfonts}
\usepackage{amssymb,amsmath,cite}
\usepackage{amsthm}
\usepackage{multirow}
\usepackage{hyperref}
\sethlcolor{yellow}  
\soulregister\cite7
\soulregister\eqref 7
\soulregister\ref7
\newcommand\be{\begin{equation}}
\newcommand\ee{\end{equation}}
\newcommand\ber{\begin{eqnarray}}
\newcommand\eer{\end{eqnarray}}
\newcommand\berr{\begin{eqnarray*}}
\newcommand\eerr{\end{eqnarray*}}
{\setlength\arraycolsep{2pt}}
\newtheorem{theorem}{Theorem}[section]
\newtheorem{proposition}{Proposition}[section]
\newtheorem{remark}{Remark}[section]

\allowdisplaybreaks

\begin{document}

\title{\bf\Large Perturbative Regularization of Electric and Magnetic Energies in a Nonlinear Electrodynamics Theory: Charged Black Holes}

\author{\it\small \rm{Tengyang Liu}\footnote{E-mail: tyl619@henu.edu.cn; ORCiD: \href{https://orcid.org/0009-0009-1598-6638}{0009-0009-1598-6638}}\\
       {\it\small \rm{College of Mathematics and Statistics}}\\
       {\it\small \rm{Henan University}}\\
       {\it\small \rm{Kaifeng 475001, P. R. China}}}
\date{}
\maketitle

\begin{abstract}

We investigate a generalized Born--Infeld-type nonlinear electrodynamics theory with a rational-function Lagrangian $\mathcal{L}(s)=s/(1-2\beta s)^k$, parametrized by $k>0$, and couple it to general relativity to construct electrically and magnetically charged black hole solutions. A key finding is that finite-energy magnetic monopoles exist only for $k>\frac14$; for $0<k\le\frac14$, the magnetic energy diverges at the origin despite the theory admitting a regular Maxwell limit, demonstrating that the standard normalization conditions do not guarantee finite-energy magnetic point sources in Born--Infeld-type theories. Under the critical mass--energy condition $M=\mathcal{E}$, the Kretschmann scalar reveals a $k$-dependent singularity structure: magnetic black holes exhibit relegated singularities for $\frac14<k<1$ and curvature-regularized for $k\ge1$, while electric black holes always retain a relegated curvature singularity. {A complementary geodesic analysis provides a dynamical diagnostic consistent with the curvature classification.} In the electrostatic sector, at fixed charge $q$ and self-energy $\mathcal{E}$, the effective electron radius can be made arbitrarily small by increasing $k$, going below the classical Born--Infeld value; remarkably, the electric self-energy remains finite even as $k\to0^+$ instead of the divergent Maxwell value. The existence and multiplicity of event horizons are analyzed, showing sensitive dependence on $k$, $\beta$, the mass $M$ of the black hole, and the gravitational constant $G$. Finally, some energy conditions arising from general relativity are examined and correlated with singularity regularization, and the causality of the optical metrics is also discussed.
\medskip
\\
\noindent{\bf Keywords}: Born--Infeld-type nonlinear electrodynamics, charged black hole, effective electron radius, energy condition, causality
\\
\noindent{\bf MSC numbers}: 83C57, 83C55, 35Q60, 78A25
\end{abstract}

\section{Introduction}\label{sec:intro}

The classical Born--Infeld theory with the Lagrangian\cite{B1,B2,born1933foundations,born1934foundations}
\begin{align}
    \mathcal{L}(s)=\frac{1}{\beta}\left(1-\sqrt{1-2\beta s}\right),\quad \beta=\frac{1}{b^2},\label{0.1}
\end{align}
solved the problem of the infinite self-energy of a point charge by imposing an upper limit on the electric field, where $s$ and $b$ are the Maxwell action density and the Born parameter, respectively. In the weak-field limit ($s\to0$), \eqref{0.1} approximates the Maxwell action $\mathcal{L}(s)=s$. This formalism has been widely applied in string theory and D-branes \cite{leigh1989dirac,zwiebach2004first}, cosmology \cite{silverstein2004scalar}, modified gravity \cite{banados2010eddington}, singularity problems \cite{deser1998born}, black holes \cite{Hoffmann1935gravitational}, and condensed matter physics \cite{wilczek1987two}. However, the classical Born--Infeld theory has inherent limitations.

On one hand, Born--Infeld electrodynamics has long been used to investigate the possible structure of the electron in classical field theory. In their seminal work, Born and Infeld \cite{born1934foundations} derived an effective electron radius $a_{\rm BI}=\beta^\frac14 q^\frac12\approx2.28\times10^{-13}$ cm, where $q$ denotes the electric charge.  It must be emphasized that this ``effective electron radius'' is a classical, model-dependent length scale arising from nonlinear electrodynamics. It does not correspond to the physical size of the electron in quantum mechanics, nor does it incorporate spin or quantum electrodynamics effects; it serves only as a characteristic scale that quantifies how the nonlinearity suppresses the divergence of the self-energy. The notion of an ``electron radius'' has always been a theoretical construct rather than a directly measurable geometric quantity \cite{Lorentz1952,Abraham1902,Poincare1906}. Modern experiments place stringent upper bounds on any possible electron structure far below the classical scale \cite{Dehmelt1988}, and
string-theoretic considerations point to vastly smaller fundamental lengths \cite{Yoneya1974,Witten1996,AmelinoCamelia2009}. These considerations motivate the exploration of whether classical nonlinear theories can naturally accommodate characteristic scales that are parametrically adjustable.

Various generalized Born--Infeld-type models have been proposed that yield different effective length scales. For example, \cite{yang2022electromagnetic} gives $a_{\rm log}\approx2.55437654\times10^{-13}$ cm for a logarithmic model and $a_{\rm arcsin}\approx2.808172264\times10^{-13}$ cm for an arcsin-type model;   \cite{liuyang2025maxwellborn} proposed a interpolated Maxwell--Born--Infeld theory and investigated the adjustment of the effective electron radius by a pair of coupled parameters. It is therefore of theoretical interest to investigate whether novel Born--Infeld-type formulations can be constructed whose intrinsic regularization scale can be made arbitrarily small through a free parameter. Such models would demonstrate the possibility of extreme suppression of the point-charge self-energy divergence within a purely classical nonlinear electrodynamic setting, without any claim of describing the actual quantum electron.

On the other hand, owing to the perfect electromagnetic duality of the classical Born--Infeld theory, when coupled to general relativity in a static spherically symmetric spacetime
\begin{align}
    \mathrm{d}s^2 = A(r)\mathrm{d}t^2 - A^{-1}(r)\mathrm{d}r^2 - r^2\mathrm{d}\theta^2 - r^2\sin^2\theta\,\mathrm{d}\phi^2,\label{static}
\end{align}
one obtains symmetric electric and magnetic charged black hole solutions \cite{Hoffmann1935gravitational,yang2022dyonically}, which asymptotically approach the Reissner--Nordstr{\"o}m form \cite{misner1973gravitation} in an electrostatic field. 
This feature is also present in many Born--Infeld-type extensions \cite{yang2022electromagnetic,kruglov2015model,kruglov2015nonlinear,kruglov2016asymptotic}. 
{However, for a dyonic point charge carrying both electric and magnetic charges, it was shown in \cite{Bronnikov2001} that no static, spherically symmetric solution with a globally regular center and nonzero electric charge exists when the system is coupled to general relativity in Born--Infeld-type models. 
This theorem, however, does not rule out the coexistence of a regular magnetic solution and a singular electric solution as distinct solutions of the same theory; indeed, regular magnetic monopole solutions were explicitly constructed in \cite{Bronnikov2001}, while their electric counterparts remain singular. 
Thus, classical Born--Infeld theory must be refined to accommodate an asymmetry between electricity and magnetism.} If one adopts a modified Maxwell action density that includes an electromagnetic coupling term with a parameter $\kappa>0$ \cite{born1933foundations, born1934foundations}, dyonically charged black holes can be successfully constructed, as their energy remains controlled near the curvature singularity $r=0$ \cite{yang2022dyonically,LiuZhang2025,yang2023mathematical}.

In this paper, we investigate a different route to electromagnetic asymmetry, based on a rational-function modification of the Maxwell Lagrangian. Specifically, we consider the model
\begin{align}
    \mathcal{L}(s)=\frac{s}{(1-2\beta s)^k},\quad k>0,\quad s<\frac{1}{2\beta},\label{model}
\end{align}
recently proposed in \cite{kruglov2024magnetic} for magnetic black hole thermodynamics and employed in \cite{liu2025zhang} for cosmological expansion. Unlike the coupling-parameter approach mentioned in \cite{liuyang2025maxwellborn}, here the nonlinearity enters through the \textit{exponent} $k$ in the denominator, called the perturbation parameter. As will be shown in Section \ref{sec:bh}, this single parameter $k$ produces a natural electric--magnetic asymmetry from the perspective of black hole energy and curvature singularity. In addition, $k$ provides a tunable mechanism for regulating both the electrostatic self-energy and the curvature singularities of charged black holes. It is worth mentioning that, for $k=1$, \eqref{model} reduces to $\mathcal{L}(s)=s/(1-2\beta s)$, which originates from vacuum polarization of arbitrary-spin particles \cite{kruglov2001pair,kruglov2008vacuum} and has been applied to black hole solutions, event horizons, and Hawking temperature \cite{kruglov2015model,kruglov2015nonlinear,kruglov2016asymptotic,LiuZhang2025}. Therefore, this paper will extend the results in \cite{LiuZhang2025}. Moreover, for $k\le0$, \eqref{model} becomes a polynomial model $f(s)=s+\sum_{i=2}^n c_i s^i$, which is not our concern. The exponentiated structure \eqref{model} is not an isolated phenomenological choice. Within the landscape of Born--Infeld-type Lagrangians with a Maxwell weak-field limit $\mathcal{L}(s)=s+{\rm O}(s^2)$ and field-strength bound $s<1/(2\beta)$, the form $s/(1-2\beta s)^k$ is the simplest one-parameter family obtained by promoting the denominator power from unity to $k$. For general $k$, it provides a minimal extension that systematically controls the degree of nonlinearity through a single exponent parameter. The pole $s=1/(2\beta)$ sets the maximum field strength, analogous to the Born parameter $b=\beta^{-\frac12}$.

This work focuses on two interconnected themes relating to the perturbation parameter $k$: (i)
the ability of the generalized rational-function model to produce an effective electron radius significantly smaller than that of the classical Born--Infeld theory, thereby demonstrating that the regularization scale can be tuned far below the classical Born--Infeld value through the exponent parameter $k$;
(ii) the rich structure of electrically and magnetically charged black holes that emerges from coupling the model to general relativity, with particular emphasis on electromagnetic asymmetry, curvature singularity regularization, event horizons, energy conditions, and the causality of the optical metrics.

A pivotal finding is that \textit{any} nonzero $k$, no matter how small, is sufficient to render the electric self-energy finite. Remarkably, the limit $k\to0^+$ does not restore the divergent Maxwellian self-energy but instead yields a finite value [see \eqref{3.22}]. Thus, even an infinitesimally weak perturbation of the Maxwell Lagrangian can regularize the classical divergence. This reveals an inherent asymmetry between energy and free charge: under strong perturbation ($k\to\infty$), both the free charge and the energy contained in any finite ball tend to zero; in the weak-field (near-Maxwell) limit, the free charge recovers the prescribed point charge $q$ while the energy remains finite. For black holes, the condition $k\le\frac14$ precludes the existence of monopoles due to divergent energy, whereas electric black holes always have finite energy and suffer no such restriction. This makes the rational-function model a Born--Infeld-type theory that naturally incorporates a dual electromagnetic asymmetry, consistent with the conclusions of  \cite{Bronnikov2001} for $0<k\le\frac14$. 
We also analyze how the parameter $k$ influences curvature singularities, event horizons, energy conditions, and the causality of the optical metrics.

The remainder of this paper is organized as follows. Section \ref{sec:prelim} introduces essential definitions and preliminary quantities. In Section \ref{sec:bh}, we construct magnetically and electrically charged black hole solutions, compute the Kretschmann curvature for intrinsic singularities, and present the electrostatic analysis of the effective regularization scale and the distributions of energy and free charge. Section \ref{sec:horizon} gives the number of event horizons in distinct parameter regions. Subsequently, in Section \ref{sec:geodesic}, we examine the geodesic completeness of the central singularity, complementing the algebraic curvature analysis with a dynamical criterion for singularity regularization. Section \ref{sec:energy} examines the energy conditions and the causality of the optical metrics. Finally, Section \ref{sec:conclusion} summarizes our key findings and conclusions.

\section{Definitions and preliminary quantities}\label{sec:prelim}

Let $A_{\mu}$ be a real-valued gauge vector potential. The electromagnetic field induced from $A_\mu$ is
\begin{align}
    F_{\mu\nu}=\partial_\mu A_\nu-\partial_\nu A_\mu.
\end{align}
We work on the Minkowski spacetime with the metric $(\eta_{\mu\nu})=\mathrm{diag}(+,-,-,-)$ with the temporal and spatial coordinates $(t,\textbf{x})$. In light of the sign convention in \cite{Ryder1996Quantum,Huang1998Quantum}, the electric and magnetic fields are defined as
\begin{align}
    \mathbf{E}=(E^1,E^2,E^3),\quad E^i=-F^{0i};\quad \mathbf{B}=(B^1,B^2,B^3),\quad B^i=-\frac12\epsilon^{ij\lambda}F_{j\lambda}.\label{matrix}
\end{align}
It will be informative to rewrite \eqref{matrix} in a matrix form as
\begin{align}
     (F^{\mu\nu})=\begin{pmatrix}
    0 & -E^1 & -E^2 & -E^3\\
    E^1 & 0 & -B^3 & B^2\\
    E^2 & B^3 & 0 & -B^1\\
    E^3 & -B^2 & B^1 & 0
\end{pmatrix}.
\end{align}

In the case where the electric and magnetic fields have only radial components, i.e., $\textbf{E}=(E^r,0,0)$ and $\textbf{B}=(\mathcal{B}^r,0,0)$, \eqref{matrix} is rewritten as
\begin{align}
    (F^{\mu\nu})=\begin{pmatrix}
    0 & -E^r & 0 & 0\\
    E^r & 0 & 0 & 0\\
    0 & 0 & 0 & -\mathcal{B}^r\\
    0 & 0 & \mathcal{B}^r & 0
\end{pmatrix},\label{2.1}
\end{align}
such that the Maxwell action density $s=-\frac{1}{4}F_{\mu\nu}F^{\mu\nu}$ is given by
\begin{align}
s=\frac{1}{2}\left((E^r)^2-(\mathcal{B}^r)^2\right). \label{2.2}
\end{align}

Considering the radial components of the electric displacement $\mathbf{D}=(\mathcal{D}^r,0,0)$ and magnetic intensity $\mathbf{H}=(H^r,0,0)$, then for any Born--Infeld (type) theory $\mathcal{L}_{\rm{BIT}}(s)$, the constitutive equations read \cite{yang2022electromagnetic}
\begin{align}
\mathcal{D}^r=\varepsilon E^r,\ \ \mathcal{B}^r=\gamma H^r,\label{2.3}
\end{align}
with the dielectrics $\varepsilon=\mathcal{L}'_{\rm{BIT}}(s)$ and permeability coefficients $\gamma=(\mathcal{L}'_{\rm{BIT}})^{-1}$. In addition, we consider the electrostatic or magnetostatic field from a point charge located at the origin,
\begin{align}
\mathcal{D}^r=\frac{q}{r^2},\ \ H^r=0;\ \ \mathcal{B}^r=\frac{g}{r^2},\ \ E^r=0,\label{2.4}
\end{align}
where $q>0$ and $g>0$ are the electric and magnetic charges, respectively. 

Proceeding within the framework of \eqref{static} and the Einstein field equations
\begin{align}
    R_{\mu\nu}=-8\pi G\left(T_{\mu\nu}-\frac{1}{2}g_{\mu\nu}T\right),\quad \mu,\nu=0,1,2,3,\label{2.5}
\end{align}
where $R_{\mu\nu}$ is the Ricci tensor and $T=g^{\mu\nu}T_{\mu\nu}$ is the trace of the energy-momentum tensor $T_{\mu\nu}$ with
\begin{align}
    T_{\mu\nu}=-\mathcal{L}'_{\rm{B-I}}(s)F_{\mu\alpha}g^{\alpha\delta}F_{\nu\delta}-g_{\mu\nu}\mathcal{L}_{\rm{B-I}}(s).\label{2.6}
\end{align}
Combining \eqref{2.5} with \eqref{2.6}, we get the time-time and $rr$ components of \eqref{2.5},
\begin{align}
    \frac{{\rm d}(r^2\cdot\frac{{{\rm d}{A}}}{{\rm d}r})}{{\rm d}r}=&16\pi G r^2\mathcal{L}_{\rm B-I}(s),\\
    \frac{{\rm d}(rA)}{{\rm d}r}=&1-8\pi Gr^2\left(\mathcal{L}_{\rm B-I}'(s)(E^r)^2-\mathcal{L}_{\rm B-I}(s)\right),\label{rr}
\end{align}
giving rise to the following charged black hole solutions
\begin{align}
A(r)&=1-\frac{2G{M}}{r}+\frac{8\pi G}{r}\int^\infty_r\mathcal{H}(\rho)\rho^2{\rm{d}}\rho,\ \ r\to\infty,\label{2.8}\\
A(r)&=1-\frac{2G({M}-\mathcal{E})}{r}-\frac{8\pi G}{r}\int^r_0\mathcal{H}(\rho)\rho^2{\rm{d}}\rho,\ \ r\to0,\label{2.9}
\end{align}
where $\mathcal{H}$ is the Hamiltonian energy density
\begin{align}
    \mathcal{H}=T_{00}=\mathcal{L}'_{\rm{B-I}}(s)(E^r)^2-\mathcal{L}_{\rm{B-I}}(s),\label{2.7}
\end{align}
and $M$, $G$, and $\mathcal{E}$ are the mass of the charged black hole, Newton's gravitational constant and the total energy generated by the point charge, respectively. Finally, in the spirit of \eqref{model}, the Hamiltonian energy density and total energy of a dyonic system induced by \eqref{2.4} are
\begin{gather}
\mathcal{H}=\frac{2\beta ks[({\mathcal{B}^r})^2+2s]+(1-2\beta s)[s+(\mathcal{B}^r)^2]}{(1-2\beta s)^{k+1}},\quad s=\frac{1}{2}\left[\left(E^r\right)^2-\left(\mathcal{B}^r\right)^2\right],\label{2.10}\\
    {\mathcal{E}}=\int_{\mathbb{R}^3}\mathcal{H}{\rm{d}}\textbf{x}=4\pi\int^\infty_0\mathcal{H}r^2\,{\rm{d}}r.
\end{gather}

\section{Charged black holes and electrostatic regularization scale}\label{sec:bh}
In this section, we respectively consider the cases of a monopole and an electrostatic field.

\subsection{A magnetically charged black hole}\label{sec:magnetic}

We begin with a monopole configuration as originally proposed by \cite{Dirac1931}, carrying a prescribed magnetic charge $g>0$. In this case, the Maxwell action density reduces to $s=-\frac{1}{2}(\mathcal{B}^r)^2$, and the second constitutive equation of \eqref{2.3} takes the form
\begin{align}
H^r=\frac{1+\beta(1-k)({\mathcal{B}^r})^2}{\left(1+\beta(\mathcal{B}^r)^2\right)^{k+1}}\,\mathcal{B}^r.
\end{align}
Its asymptotic behavior is given by
\begin{align}
H^r&=\frac{g}{r^2}+{\rm{O}}(r^{-6}),\quad r\to\infty;\label{3.2}\\
H^r&=\frac{(1-k)}{\beta^kg^{2k-1}}r^{4k-2}+{\rm{O}}(r^{4k+2}),\quad r\to0,\;\; k\neq1;\label{3.3}\\
H^r&=\frac{r^6}{\beta^2g^3}+{\rm{O}}(r^{10}),\quad r\to0,\;\; k=1.\label{3.4}
\end{align}
\eqref{3.2} always reproduces Coulomb's law at infinity, and the total free magnetic charge in $\mathbb{R}^3$ is
\begin{align}
g_{\rm{free}}=\frac1{4\pi}\int_{\mathbb{R}^3}\nabla\cdot\textbf{H}\,{\rm{d}}x
=\int^\infty_0\frac{\rm{d}}{{\rm{d}}r}(r^2H^r)\,{\rm{d}}r
=(r^2H^r)\big|_{r=0}^{r=\infty}=g.
\end{align}

The Hamiltonian energy density following from \eqref{2.7} or \eqref{2.10} reads
\begin{align}
\mathcal{H}=-\mathcal{L}(s)=\frac{(\mathcal{B}^r)^2}{2\left(1+\beta (\mathcal{B}^r)^2\right)^k},
\quad \mathcal{B}^r=\frac{g}{r^2},\label{new1}
\end{align}
with the asymptotic expansions
\begin{align}
\mathcal{H}&=\frac{g^2}{2r^4}-\frac{k\beta{g^4}}{2r^8}+{\rm{O}}\left(r^{-12}\right),\quad r\to\infty;\\
\mathcal{H}&=\frac{r^{4k-4}}{2\beta^kg^{2k-2}}+{\rm{O}}\left(r^{4k}\right),\quad r\to0.
\end{align}
Correspondingly, the energy of the magnetic black hole behaves as
\begin{align}
\mathcal{E}&=\frac{2\pi{g}^2}{r}-\frac{2k\beta\pi{g}^4}{5r^5}+{\rm{O}}\left(r^{-9}\right),\quad r\to\infty;\label{3.8}\\
\mathcal{E}&=4\pi\int^r_0\biggl(\frac{\rho^{4k-4}}{2\beta^kg^{2k-2}}+{\rm{O}}\left(\rho^{4k}\right)\biggr)\rho^2\,{\rm{d}}\rho,\quad r\to0.\label{3.9}
\end{align}
From \eqref{3.9}, the magnetic energy of a monopole may diverge as $r\to0$ for some $k$. To illustrate this, we consider the total energy
\begin{align}
\frac{\mathcal{E}}{4\pi}=\int^\infty_0\frac{g^2\,r^{4k-2}}{2(r^4+\beta g^2)^k}\,{\rm d}r.\label{3.10}
\end{align}
With the substitution $\omega= r^4/(\beta g^2)$, equation \eqref{3.10} becomes
\begin{align}
\frac{\mathcal{E}}{4\pi}=\frac{g^\frac32\beta^{-\frac14}}{8}\int_0^\infty \frac{\omega^{k-\frac54}}{(1+\omega)^k}{\rm d}\omega=\frac{g^\frac32\beta^{-\frac14}}{8}B\left(\frac{4k-1}{4},\frac{1}{4}\right).\label{total magnetic energy}
\end{align}
The Beta integral converges if and only if $k>\frac14$. Hence the energy integral diverges for
\begin{align}
k \le \frac{1}{4},
\end{align}
such that \eqref{3.10} can be rewritten as
\begin{align}
    \frac{\mathcal{E}}{4\pi}=\frac{r^{4k-1}}{2(4k-1)\beta^k g^{2k-2}}-\frac{kr^{4k+3}}{2(4k+3)\beta^{k+1} g^{2k}}+ {\rm O}(r^{4k+7}),\quad r\to0,\quad k>\frac14.
\end{align}

With the condition $k>\frac14$ ensuring a finite energy, the magnetically charged black hole solutions that follow from \eqref{3.8} and \eqref{3.10} are
\begin{align}
A(r)&=1-\frac{2GM}{r}+\frac{4\pi{G}g^2}{r^2}-\frac{4\pi Gk\beta{g^4}}{5r^6}+{\rm{O}}\left(r^{-10}\right),\quad r\to\infty;\label{3.11}\\
A(r)&= 1 - \frac{2G(M-\mathcal{E})}{r}-\frac{4\pi G}{(4k-1)\beta^k g^{2k-2}}r^{4k-2}+\frac{4\pi G k}{(4k+3)\beta^{k+1}g^{2k}}r^{4k+2}+{\rm O}(r^{4k+6}),\quad r\to0.\label{3.12}
\end{align}
In view of \eqref{3.11} and \eqref{3.12}, we can observe that $k$ significantly contributes to the evolution of $A(r)$. Therefore, in the following analysis, we will examine the impact of the parameter $k$ on the global magnetic black hole solution. For convenience, we set $4\pi=G=g=M=\beta=1$ and choose $k = 0.3, 0.6, 1, 2, 5$ to cover all key parameter regimes ($k>\frac14$). For each set of parameters, we numerically evaluate $A(r)$ on $r\in[10^{-4}, \infty)$ via
\begin{align}
A_{\text{num}}(r) = 1 - \frac{2(1-\mathcal{E})}{r} - \frac{1}{r} \int_0^r \frac{\rho^{4k-2}}{(1+\rho^4)^k} {\rm d}\rho,\quad \mathcal{E}=\int^\infty_0\mathcal{H}(\rho)\rho^2{\rm d}\rho,
\end{align}
with $\mathcal{H}$ given by \eqref{new1}. Before presenting the plot, we first compute the total magnetic energy \eqref{3.10}, summarized in the following table.
\begin{table}[htbp]
    \centering
    \begin{tabular}{c|c|c|c|c|c}
     \hline
        $k$ & 0.3&0.6&1&2&5 \\
         \hline
         Total magnetic energy $\mathcal{E}$& 5.89916&1.85407&1.11072&0.833041&0.626407\\
         \hline
    \end{tabular}
    \caption{Numerical values of \eqref{3.10}.}
    \label{tab:totalmagneticenergy}
\end{table}

Combining Table \ref{tab:totalmagneticenergy} with $A_\text{num}(r)$, we present the following plot to illustrate the influence of $k$ on $A(r)$.
\begin{figure}[htbp]
    \centering
    \includegraphics[width=0.5\linewidth]{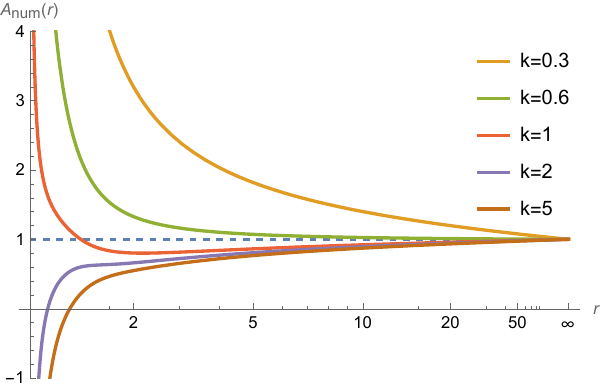}
    \caption{This plot illustrates the influence of $k$ on the evolution of magnetic black hole solutions. A significant influence always occurs at small $r$. At infinity, $A_{\rm num}(r)$ always approaches $1$.}
    \label{fig:Anum}
\end{figure}

Note that Figure \ref{fig:Anum} raises an important question: Can the asymptotic expansions \eqref{3.11} and \eqref{3.12} respectively provide a good fit for the images of the exact black hole solutions at large $r$ and small $r$? To address this issue of the gradual unfolding rationality, we present the following plots as an example with $k = 0.3$.
\begin{figure}[H]
    \centering
    \begin{minipage}{0.45\textwidth}
        \centering
        \includegraphics[width=\linewidth]{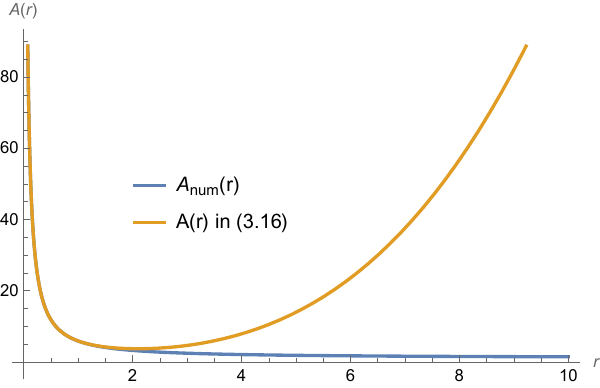}
    \end{minipage}
    \hfill
    \begin{minipage}{0.45\textwidth}
        \centering
        \includegraphics[width=\linewidth]{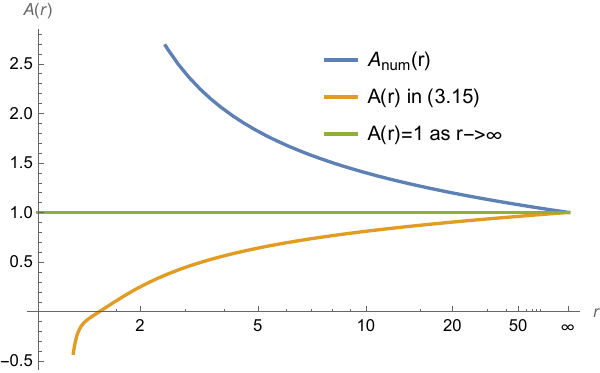}
    \end{minipage}
    \caption{The fitting of the asymptotic expansions \eqref{3.11} and \eqref{3.12} to the global numerical solution at $k=0.3$. The left panel shows the near-origin region where \eqref{3.12} accurately matches the full solution, while the right panel shows the far region where \eqref{3.11} becomes valid.}
    \label{fig:Anum+2}
\end{figure}

Therefore, as $r\to0$, in view of the left plot in Figure \ref{fig:Anum+2}, \eqref{3.12} can be considered a reliable asymptotic solution, which will facilitate our analysis of the properties of the magnetic black hole singularity in the following content. The curvature singularity is characterized by the Kretschmann scalar
\begin{align}
K=R_{\mu\nu\alpha\beta}R^{\mu\nu\alpha\beta}
=\left(A''(r)\right)^2+\frac{4\left(A'(r)\right)^2}{r^2}+\frac{4\left(A(r)-1\right)^2}{r^4},\label{3.13}
\end{align}
which is a coordinate-invariant quantity ideally suited for analyzing intrinsic singularities. Substituting the near-origin expansion \eqref{3.12} into \eqref{3.13} yields
\begin{align}
K=&\frac{48G^2(M-\mathcal{E})^2}{r^6}+\frac{128\pi G^2(M-\mathcal{E})(4k^2-7k+3)}{(4k-1)\beta^k g^{2k-2}}\,r^{4k-7}- \frac{128\pi G^2 k^2(4k+1)(M-\mathcal{E})}{(4k+3)\beta^{k+1}g^{2k}}r^{4k-3}\notag\\
&+ \frac{128\pi^2 G^2(32k^4-80k^3+82k^2-38k+7)}{(4k-1)^2\beta^{2k}g^{4k-4}}r^{8k-8}-\frac{512\pi^2G^2k^2(16k^3-8k^2-3k+2)}{(4k-1)(4k+3)\beta^{2k+1}g^{4k-2}}r^{8k-4}+{\rm O}(r^{8k}).\label{3.14}
\end{align}
When $M\neq\mathcal{E}$, the singularity at $r=0$ behaves as $K\sim r^{-6}$, which is the same power law as in the Schwarzschild case. If instead we impose the critical mass-energy condition $M=\mathcal{E}$---i.e. the gravitational mass equals the total energy of the field \cite{brewin2007simple}---the dominant term in \eqref{3.14} changes and is given by $r^{8k-8}$. We are led to the following conclusions:
\begin{theorem}\label{thm3.1}
Under the critical mass-energy condition $M=\mathcal{E}$, the behavior of the Kretschmann curvature near $r=0$ is as follows:
\begin{enumerate}
\item[(i)] For $k\in(\frac{1}{4},1)$, $K\sim r^{8k-8}<r^{-6}$, so that the curvature singularity $r=0$ is relegated---its severity is reduced compared to the Schwarzschild case.
\item[(ii)] For $k\in[1,\infty)$, $K$ remains proportional to $r^{8k-8}$ as in case (i), but now $8k-8\ge0$, so that the magnetically charged black hole is free of a curvature singularity; $r=0$ is regularized.
\end{enumerate}
\end{theorem}

In summary, for the purely magnetic sector of the model \eqref{model}, a magnetically charged black hole cannot exist for $k\in(0,\frac{1}{4}]$ because its energy diverges near $r=0$. For $k\in(\frac{1}{4},1)$ the curvature singularity is relegated, while for $k\in[1,\infty)$ the singularity is completely regularized. These conclusions underscore a novel aspect of the rational-function model: unlike the classical Born--Infeld theory \cite{born1934foundations} and its widely studied extensions \cite{yang2022electromagnetic, kruglov2015model,Hoffmann1935gravitational,kruglov2015nonlinear,kruglov2016asymptotic,LiuZhang2025,Bronnikov2001}, satisfying the normalization conditions $\mathcal{L}(0)=0$ and $\mathcal{L}'(0)=1$ does not suffice to guarantee finite-energy monopole solutions. For $0<k\le\frac14$, the magnetic energy of a point monopole diverges near the origin, even though the theory admits a perfectly regular weak-field Maxwell limit. This failure occurs precisely because the exponent $k$ in the denominator $(1-2\beta s)^k$ alters the behavior of the Hamiltonian density in a way that is not constrained by the normalization conditions. The rational-function model thus serves as a concrete example showing that the space of Born--Infeld-type theories admits both finite-energy and infinite-energy branches, separated by a critical value of the perturbation parameter $k$.

\subsection{Electrostatic regularization scale and distributions of energy and free charge}\label{sec:electron}

\begin{figure}[htbp]
    \centering
    \includegraphics[width=0.5\linewidth]{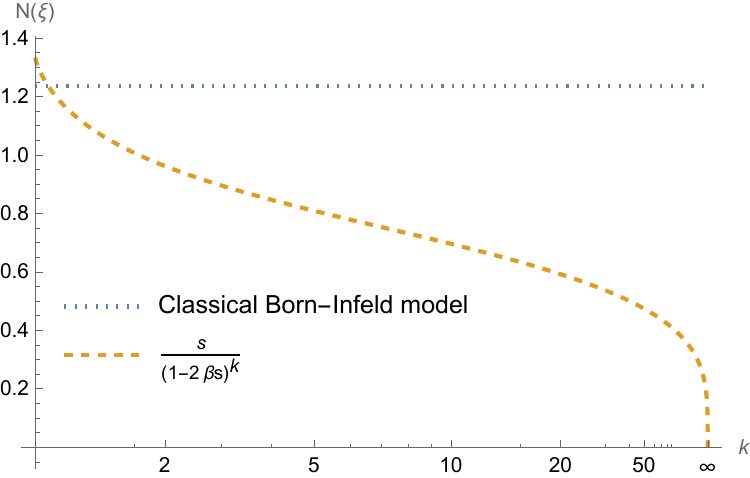}
    \caption{A plot of $N(\xi)$ of \eqref{3.21}. We compare the result of the classical Born--Infeld model $N_{\rm BI}(\xi)\approx1.23605$ \cite{born1934foundations} with that of \eqref{model}. In the rational-function model, increasing $k$ reduces $N(\xi)$, and thereby the effective regularization scale can be reduced to an arbitrarily small value.}
    \label{fig:0}
\end{figure}

We investigate the effective regularization scale (often called the effective electron radius in this classical context) in an electrostatic field with $s=\frac{1}{2}(E^r)^2$.  The electrostatic constitutive equations \eqref{2.3}, excluding the magnetic sector, read
\begin{align}
\mathcal{D}^r=\frac{q}{r^2}=\frac{1+(k-1)\beta(E^r)^2}{(1-\beta(E^r)^2)^{k+1}}E^r,\label{3.15}
\end{align}
where $q>0$ is the electric charge, and this equation can be recast into
\begin{align}
    \beta(\mathcal{D}^r)^2=\frac{\beta q^2}{r^4}=\frac{\left(1+(k-1)\xi\right)^2}{(1-\xi)^{2k+2}}\xi,\quad \xi=\beta (E^r)^2,\label{3.16}
\end{align}
giving rise to
\begin{align}
    r\to0,\quad \xi\to1;\quad r\to\infty,\quad \xi\to0.\label{3.17}
\end{align}
The Hamiltonian energy density can be expressed as
\begin{align}
    \mathcal{H}=\frac{\xi+(2k-1)\xi^2}{2\beta(1-\xi)^{k+1}}>0,\quad \xi\in[0,1),\label{3.18}
\end{align}
giving rise to the electric energy
\begin{align}
    \frac{\mathcal{E}}{4\pi}=\int^\infty_0\mathcal{H}r^2\,{\rm{d}}r=\int^\infty_0\frac{\xi+(2k-1)\xi^2}{2\beta(1-\xi)^{k+1}}r^2{\rm{d}}r.\label{3.19}
\end{align}
Replacing $\beta(\mathcal{D}^r)^2$ by $x^{-4}$ in \eqref{3.16}, we obtain
\begin{align}
    {\rm{d}}x=-\frac{1+(5k-2)\xi+(2k^2-3k+1)\xi^2}{4(1-\xi)\xi^\frac54(1+(k-1)\xi)\sqrt{(1-\xi)^{-1-k}(1+(k-1)\xi)}}{\rm{d}}\xi.\label{3.20}
\end{align}
Substituting \eqref{3.16} and \eqref{3.20} into \eqref{3.19}, we have
\begin{align}
    \frac{\mathcal{E}}{4\pi}&\equiv N(\xi)\cdot\frac{q^2}{a_R}\notag\\
    &=\frac{q^2}{a_R}\int^1_0\mathcal{N}(\xi;k){\rm d}\xi\notag\\
    &=\frac{q^2}{a_R}\int^1_0\frac{(1+(2k-1)\xi)\left((2k^2-3k+1)\xi^2+(5k-2)\xi+1\right)}{8\xi^\frac34(1-\xi)((k-1)\xi+1)^2\sqrt{(1-\xi)^{-k-1}(1+(k-1)\xi)}}{\rm{d}}\xi,\label{3.21}
\end{align}
where
\begin{align}
    a_R=q^{\frac12}\beta^{\frac14}
\end{align}
is an \textit{intrinsic scale}, called the effective electron radius. At fixed charge $q$ and Born parameter $\beta$, $a_R$ is independent of the perturbation parameter $k$. To reflect the energy characteristics of \eqref{model}, we plot $N(\xi)$ as a function of $k$ in Figure \ref{fig:0}.

In Figure \ref{fig:0}, the energy function $N(\xi)$ is seen to approach a finite upper bound as $k\to0^+$. This suggests that the electric self-energy might remain finite in the Maxwell limit. However, the precise value of this bound cannot be obtained by simply setting $k\to0^+$ in the integrand. To see why, we first write down the pointwise limit of the integrand. Setting $k\to0^+$ in $\mathcal{N}(\xi;k)$ gives
\begin{align}
 \lim_{k\to0^+}\mathcal{N}(\xi;k)=\frac{1}{8\xi^{\frac34}}, 
\label{eq:pointwiselimit}
\end{align}
which is integrable on $[0,1]$ and yields the pointwise integral
\begin{align}
 \int_0^1\lim_{k\to0^+}\mathcal{N}(\xi;k)\,\mathrm{d}\xi
=\int_0^1\frac{\mathrm{d}\xi}{8\xi^{\frac34}}=\frac12. 
\label{eq:pointwiseintegral}
\end{align}
If one could interchange the limit and the integral, one would conclude $N(\xi)=\frac12$. This is, however, not the case. The pointwise limit \eqref{eq:pointwiselimit} is obtained by setting $k\to0^+$ at fixed $\xi$, and therefore describes only the region where $\xi$ stays away from $1$. Near $\xi=1$, the denominator of $\mathcal{N}(\xi;k)$ contains the factor
\begin{align}
 \left(1+(k-1)\xi\right)^{\frac52},  \label{3.30b}
\end{align}
which tends to $k^{\frac52}$ as $\xi\to1$. For small $k$, this factor is extremely small near $\xi=1$, while it is of order one away from $\xi=1$. As a result, the integrand is sharply amplified in a narrow region near $\xi=1$, and the width of this region shrinks as $k\to0^+$ while its height grows without bound. In other words, a \textit{boundary layer} forms near $\xi=1$, and its contribution is not captured by the pointwise limit \eqref{eq:pointwiselimit}. We therefore examine the behavior of $N(\xi)$ for small $k$ (hence \eqref{model} approximates pure Maxwell theory) in detail below.

Recall that the integral representation \eqref{3.21} gives
\begin{align}
N(\xi)=\int_0^1\mathcal{N}(\xi;k)\,\mathrm{d}\xi,
\quad  \mathcal{N}(\xi;k)
=\frac{\left(1+(2k-1)\xi\right)\left((2k^2-3k+1)\xi^2+(5k-2)\xi+1\right)}
{8\,\xi^{\frac34}(1-\xi)^{\frac{1-k}{2}}\left(1+(k-1)\xi\right)^{\frac52}}.\label{eq:Noriginal}
\end{align}
The structure of \eqref{eq:Noriginal} shows that the naive interchange of limit and integration is not legitimate. Indeed, the boundary-layer analysis below, combined with the numerical results in Table \ref{tab:Nlimit-resolved} and analytical results in \eqref{eq:Nexact}, will show that
\begin{align}
 \lim_{k\to0^+}\int_0^1\mathcal{N}(\xi;k)\,\mathrm{d}\xi
=\frac43
\neq\frac12
=\int_0^1\lim_{k\to0^+}\mathcal{N}(\xi;k)\,\mathrm{d}\xi. 
\label{eq:nointerchange}
\end{align}
Thus the limit and the integral do not commute, and the dominated convergence theorem cannot be applied directly. The failure of interchange is entirely due to the boundary layer near $\xi=1$: its measure tends to zero as $k\to0^+$, but its amplitude grows without bound, so that its contribution survives in the limit.

To resolve this problem, we split the integral \eqref{eq:Noriginal} at $\xi=1-k\Lambda$, with $\Lambda=50$ called the boundary-layer cutoff parameter, into a regular part and a boundary-layer part,
\begin{align}
N(\xi)=N_{\rm reg}(k;\Lambda)+N_{\rm BL}(k),
\label{eq:Nsplit}
\end{align}
{where}
\begin{align}
 N_{\rm reg}(k;\Lambda)=\int_0^{1-k\Lambda}\mathcal{N}(\xi;k)\,\mathrm{d}\xi, 
\label{eq:Nreg}\\ N_{\rm BL}(k)=\int_{1-k\Lambda}^{1}\mathcal{N}(\xi;k)\,\mathrm{d}\xi. 
\label{eq:NBL}
\end{align}
In the boundary-layer integral \eqref{eq:NBL} we introduce the rescaled variable $1-\xi=k\zeta$ with $ \zeta\in[0,\Lambda]$, so that
\begin{align}
 N_{\rm BL}(k)=\int_0^{\Lambda}\mathcal{N}(1-k\zeta;k)\,k\,\mathrm{d}\zeta, 
\label{eq:NBLrescaled}
\end{align}
where
\begin{align}
     \mathcal{N}(1-k\zeta;k)=\dfrac{k^{\frac k2-1}[2-(2k-1)\zeta]\cdot[2(k+1)-k(4k-1)\zeta+k(2k^2-3k+1)\zeta^2]}{8\zeta^{\frac{1-k}2}(1-k\zeta)^{\frac34}(1-(k-1)\zeta)^{\frac52}}.\label{3.37c}
\end{align}
In this variable, the boundary layer is stretched to unit width, and the resulting integrand is smooth. This makes it possible to evaluate \eqref{eq:Nreg} and \eqref{eq:NBLrescaled} both numerically and analytically. It is important to note that, since $1-\xi=k\zeta$ with $0\le \xi\le 1$, the cutoff must satisfy $\Lambda\le 1/k$ at fixed $k>0$. Therefore the limit $\Lambda\to\infty$ cannot be taken at fixed $k$. In the analytical treatment, particular attention is paid to the order of the limits: for each fixed $\Lambda$, the limit $k\to0^+$ is taken first, and only then is $\Lambda\to\infty$ taken.

\medskip
\textbf{Numerical values of \eqref{eq:Nreg} and \eqref{eq:NBLrescaled}.}

The numerical results are summarized in Table \ref{tab:Nlimit-resolved}. The regular part is computed with Mathematica's \texttt{"GlobalAdaptive"} method, and the boundary-layer part with the \texttt{"DoubleExponential"} method after the substitution $1-\xi=k\zeta$. Working precision is set to $60$ and \texttt{MaxRecursion} to $500$. It is worth noting that the choice of the $k$ values in Table \ref{tab:Nlimit-resolved} is not arbitrary. For the numerical evaluation of the integral representation \eqref{3.21} without separating the boundary layer, the value $N(\xi)\approx\frac12$ is first obtained at $k=10^{-9}$. For $k<10^{-9}$, the naive numerical integration gradually deviates from $\frac12$ and approaches $\frac43$. This apparent agreement at $k=10^{-9}$ is misleading: the naive integration fails to resolve the boundary layer near $\xi=1$, and therefore misses its contribution. The following table gives more details.
\begin{table}[htbp]
\centering
\caption{Numerical values of $N(\xi)$ without separating the boundary layer.}
\medskip
\renewcommand{\arraystretch}{1.3}
\begin{tabular}{c|c|c|c|c}
\hline
$k$      & $10^{-3}$ & $10^{-6}$ & $10^{-8}$    & $10^{-9}$ \\
\hline
$N(\xi)$ &1.3319441216& 1.3333307915 &1.3333333002    & 0.5\\
\hline
\end{tabular}
\label{tab0.5}
\end{table}

Therefore, splitting the integral at $\xi=1-k\Lambda$ and treating the boundary-layer part separately is essential for resolving the possible limit $N(\xi)\to\frac43$. The exact value is established analytically below, while Table \ref{tab:Nlimit-resolved} illustrates this splitting numerically.

\begin{table}[htbp]
\centering
\caption{Boundary-layer numerical values at the finite cutoff $\Lambda=50$. At this fixed cutoff, $N_{\rm reg}(k;50)$ and $N_{\rm BL}(k)$ differ from $\frac12$ and $\frac56$ by the equal and opposite remainder $R(50)\approx0.00497$; their sum $N(\xi)$ is already close to $\frac43$. The separate limits $N_{\rm reg}\to\frac12$ and $N_{\rm BL}\to\frac56$ are attained only as $\Lambda\to\infty$, as shown in Table
\ref{tab:LambdaScan} and estimated in \eqref{eq:Remainder}.}
\medskip
\renewcommand{\arraystretch}{1.3}
\begin{tabular}{c|c|c|c|c|c}
 \hline
$k$ & $N_{\rm reg}(k;\Lambda)$ & $N_{\rm BL}(k)$ & $N({\xi})$ & $N_{\rm reg}(k;\Lambda)-\frac12$ & $N_{\rm BL}(k)-\frac56$ \\
\hline
$10^{-9}$  & 0.504974601998  & 0.828358727643 & 1.333333329641 & 0.004974601998 & -0.004974605690 \\
$10^{-12}$ & 0.504974604567  & 0.828358728761 & 1.333333333328 & 0.004974604567 & -0.004974604572 \\
$10^{-15}$ & 0.504974604568  & 0.828358728765 & 1.333333333333 & 0.004974604568 & -0.004974604568 \\
 \hline
\end{tabular}
\label{tab:Nlimit-resolved}
\end{table}

The numerical results in Table \ref{tab:Nlimit-resolved} show that, at the finite cutoff $\Lambda=50$, $N_{\rm reg}(k;50)$ and $N_{\rm BL}(k)$ approach $\frac12+R(50)$ and $\frac56-R(50)$ respectively, with $R(50)\approx0.00497$. Their sum is therefore
\begin{align}
N(\xi)=N_{\rm reg}(k;\Lambda)+N_{\rm BL}(k)
=\Bigl(\tfrac12+R(\Lambda)\Bigr)+\Bigl(\tfrac56-R(\Lambda)\Bigr)
=\frac43,
\label{eq:Nlimitfinal}
\end{align}
independently of $\Lambda$; the remainder cancels at each fixed $\Lambda$. The slight variation of $R(50)$ across the three $k$ values in Table \ref{tab:Nlimit-resolved} is due to the finite working precision of the numerical integration; in the limit $k\to0^+$ at fixed $\Lambda$, $R(\Lambda)$ is independent of $k$. This confirms that the pointwise limit $\frac12$ is not the true limit of the integral. The difference $\frac56$ arises entirely from the boundary layer $\xi\to1^-$, whose measure tends to zero but whose amplitude grows without bound as $k\to0^+$. The analytical evaluation below establishes the exact value of the boundary-layer contribution; the numerical results here confirm it.

\begin{remark}\label{rem:Lambda}
The boundary-layer cutoff parameter $\Lambda$ in \eqref{eq:Nsplit} and \eqref{eq:NBLrescaled} separates the regular region $\xi\in[0,1-k\Lambda]$ from the boundary-layer region $\xi\in[1-k\Lambda,1)$. Its role is to ensure that the entire boundary layer near $\xi=1$ is included in the second region, so that the boundary-layer contribution is not missed by the numerical integration. In the subsequent analytical evaluation, for each fixed $\Lambda$, the limit $k\to0^+$ is taken first, and only then is $\Lambda\to\infty$ taken; the finite value $\Lambda=50$ used here is only a numerical cutoff. The deviations of $N_{\rm reg}(k;\Lambda)$ from $\frac12$ and of $N_{\rm BL}(k)$ from $\frac56$ in Table \ref{tab:Nlimit-resolved} are the numerical manifestation of the remainder $R(\Lambda)$ in \eqref{eq:Remainder}. At $\Lambda=50$, the integral in \eqref{eq:Remainder} evaluates numerically to $\approx0.00497$, consistent with the tabulated deviation. These deviations are equal and opposite and cancel in the sum, which is independent of $\Lambda$ at each fixed $\Lambda$; the $O(\Lambda^{-1})$ corrections cancel between the two parts, and the sum approaches $\frac43$ as $\Lambda\to\infty$. To illustrate the role of the boundary-layer cutoff parameter $\Lambda$, we present Table \ref{tab:LambdaScan}, which shows the dependence of $N_{\rm reg}(k;\Lambda)$ and $N_{\rm BL}(k)$ on $\Lambda$ at fixed $k=10^{-12}$.
\begin{table}[htbp]
    \centering
    \begin{tabular}{c|c|c|c|c}
        \hline
        $\Lambda$ & 50 & 500 & 5000 & 50000\\
        \hline
        $N_{\rm reg}(k;\Lambda)$ & 0.504974605 & 0.500499750 & 0.500049997 & 0.500004994 \\
        \hline
        $N_{\rm BL}(k)$& 0.828358729 & 0.832833584  & 0.833283336 & 0.833328340 \\
        \hline
    \end{tabular}
    \caption{Numerical values of $N_{\rm reg}(k;\Lambda)$ and $N_{\rm BL}(k)$ for distinct values of $\Lambda$ and fixed $k=10^{-12}$. As $\Lambda$ increases, $N_{\rm reg}(k;\Lambda)$ decreases towards $\frac12$ and $N_{\rm BL}(k)$ increases towards $\frac56$, at the rate $O(\Lambda^{-1})$ predicted by \eqref{eq:Remainder}.}
    \label{tab:LambdaScan}
\end{table}
\end{remark}

\medskip
\textbf{Analytic values of \eqref{eq:Nreg} and \eqref{eq:NBLrescaled}.}

We now show that the regular and boundary-layer integrals admit exact analytic limits by working in the rescaled variable $1-\xi=k\zeta$, $\zeta\in[0,\Lambda]$. In what follows, the limits $k\to0^+$ and $\Lambda\to\infty$ are always understood in the iterated sense $\lim_{\Lambda\to\infty}\lim_{k\to0^+}$, with $k\to0^+$ taken first at fixed $\Lambda$, and $\Lambda\to\infty$ taken afterwards. This is necessary because the cutoff must satisfy $\Lambda\le1/k$ at fixed $k>0$, so that $\Lambda\to\infty$ cannot be taken at fixed $k$.

For each fixed $\Lambda>0$, we restrict to $0<k<1/\Lambda$, so that $1-k\zeta\ge 1-k\Lambda>0$ on $0<\zeta<\Lambda$. On this fixed interval, the explicit form \eqref{3.37c} shows that
\begin{align}
\bigl|k\,\mathcal{N}(1-k\zeta;k)\bigr|\le C_\Lambda\,\zeta^{-\frac12},
\qquad 0<\zeta<\Lambda,\quad 0<k<1/\Lambda,
\label{eq:fixedLambdaBound}
\end{align}
with $C_\Lambda>0$ depending on $\Lambda$ but not on $k$. Indeed, as $\zeta\to0^+$ the factor $\zeta^{-(1-k)/2}\le\zeta^{-1/2}$ for $0<k<1$, while all remaining factors in \eqref{3.37c} are bounded uniformly in $k\in(0,1/\Lambda)$ and $\zeta\in(0,\Lambda)$; as $\zeta\to\Lambda^-$, the factor $(1-k\zeta)^{-3/4}$ is bounded by $(1-k\Lambda)^{-3/4}$, which is finite and independent of $k$ on $0<k<1/\Lambda$, and the factor $(1-(k-1)\zeta)^{-5/2}$ equals $(1+(1-k)\zeta)^{-5/2}$, which is bounded by $1$ on $0<\zeta<\Lambda$ for $0<k<1$. For $\zeta\ge\Lambda$, the same argument gives $\bigl|k\,\mathcal{N}(1-k\zeta;k)\bigr|\le C'_\Lambda\,\zeta^{-3/2}$,
since the large-$\zeta$ behavior of \eqref{3.37c} is $\zeta^{-(1-k)/2-3/4-5/2+2}=\zeta^{-(1-k)/2-5/4}\le\zeta^{-5/4}$ for $0<k<1$, which is bounded by $\zeta^{-3/2}$ up to a constant; this bound is integrable on $[\Lambda,\infty)$. The bound \eqref{eq:fixedLambdaBound} is integrable on $(0,\Lambda)$ and independent of $k$. Moreover,
\begin{align}
k\,\mathcal{N}(1-k\zeta;k)\longrightarrow\frac{\zeta+2}{4\sqrt{\zeta}(1+\zeta)^{\frac52}},
\quad \zeta>0,\quad k\to0^+,
\label{eq:Flimit}
\end{align}
at fixed $\zeta$. Accordingly,
\begin{align}
\lim_{k\to0^+}N_{\rm reg}(k;\Lambda)
=\int_0^{1}\frac{\mathrm{d}\xi}{8\xi^{\frac34}}+R(\Lambda)
=\frac12+R(\Lambda),
\label{eq:NregLimit}
\end{align}
where $R(\Lambda)$ is the contribution of the outer boundary-layer tail. To derive its asymptotic behavior, we rewrite this tail in the rescaled variable $\zeta=(1-\xi)/k$. For any fixed $K>\Lambda$ and $\delta>0$, dominated convergence on the fixed interval $[\Lambda,\mathcal{K}]$
gives
\begin{align}
\lim_{k\to0^+}\int_\Lambda^{\mathcal{K}}k\,\mathcal{N}(1-k\zeta;k)\,\mathrm{d}\zeta
=\int_\Lambda^{\mathcal{K}}\frac{\zeta+2}{4\sqrt{\zeta}(1+\zeta)^{\frac52}}\,\mathrm{d}\zeta .
\label{eq:RtailK}
\end{align}
Here \eqref{eq:fixedLambdaBound} and its extension to $\zeta\ge\Lambda$ are used on $[\Lambda,\mathcal{K}]$, and \eqref{eq:Flimit} gives the pointwise limit. The contribution from $\zeta\in[K,(1-\delta)/k]$ is bounded by $\int_\mathcal{K}^\infty\zeta^{-3/2}\,d\zeta=O(\mathcal{K}^{-1/2})$, uniformly in $k$, by the same estimate. Letting $\mathcal{K}\to\infty$ and then
$\delta\to0$ yields
\begin{align}
R(\Lambda)=\int_\Lambda^\infty
\frac{\zeta+2}{4\sqrt{\zeta}(1+\zeta)^{\frac52}}\,\mathrm{d}\zeta
=O(\Lambda^{-1}),\qquad \Lambda\to\infty.
\label{eq:Remainder}
\end{align}
Table \ref{tab:LambdaScan} provides numerical support for this $O(\Lambda^{-1})$ behavior; it does not replace the analytical estimate \eqref{eq:Remainder}. Correspondingly, $\lim_{k\to0^+}N_{\rm BL}(k)=\frac56-R(\Lambda)$. The two remainders are equal and opposite, so that their sum is independent of $\Lambda$ up to $O(\Lambda^{-1})$ and equals $4/3$ in the limit $\Lambda\to\infty$.

For the boundary-layer part in \eqref{eq:Nsplit}, we still work in the rescaled variable $1-\xi=k\zeta$, $\zeta\in[0,\Lambda]$, so that
\begin{align}
N_{\rm BL}(k)
=\int_0^{\Lambda}k\,\mathcal{N}(1-k\zeta;k)\,\mathrm{d}\zeta .
\label{eq:NBLzeta}
\end{align}
Since $1-\xi=k\zeta$ with $0\le\xi\le1$, the cutoff parameter must satisfy $\Lambda\le1/k$ at fixed $k$. Hence $\Lambda\to\infty$ cannot be taken at fixed $k$. The correct iterated limit is
\begin{align}
\lim_{\Lambda\to\infty}\lim_{k\to0^+}N_{\rm BL}(k)
=\lim_{\Lambda\to\infty}\lim_{k\to0^+}
\int_0^{\Lambda}k\,\mathcal{N}(1-k\zeta;k)\,\mathrm{d}\zeta .
\label{eq:NBLremoveLambda}
\end{align}
Since the bound \eqref{eq:fixedLambdaBound} and the pointwise limit \eqref{eq:Flimit} have been established for $0<\zeta<\Lambda$, dominated convergence on the fixed interval $(0,\Lambda)$ gives
\begin{align}
\lim_{k\to0^+}N_{\rm BL}(k)
=\int_0^{\Lambda}\frac{\zeta+2}{4\sqrt{\zeta}(1+\zeta)^{\frac52}}\,\mathrm{d}\zeta
+R_{\rm BL}(\Lambda),
\label{eq:NBLfixed}
\end{align}
where 
\begin{align}
R_{\rm BL}(\Lambda)=-\int_\Lambda^\infty
\frac{\zeta+2}{4\sqrt{\zeta}(1+\zeta)^{\frac52}}\,d\zeta=-R(\Lambda)
\end{align}
is the remainder from the outer boundary-layer tail $\zeta\in[\Lambda,\infty)$; it is negative and cancels $R(\Lambda)$ in \eqref{eq:Nexact}. Only after this step is $\Lambda\to\infty$ taken in the limiting integral, yielding
\begin{align}
\lim_{\Lambda\to\infty}\lim_{k\to0^+}N_{\rm BL}(k)
=\int_0^{\infty}\frac{\zeta+2}{4\sqrt{\zeta}(1+\zeta)^{\frac52}}\,\mathrm{d}\zeta
=\frac56 .
\label{eq:NBLlimit}
\end{align}
The opposite order, $\lim_{k\to0^+}\lim_{\Lambda\to\infty}$, would be illegitimate at fixed $k$ because $\Lambda\le1/k$, and would also miss the boundary-layer contribution.

Combining \eqref{eq:NregLimit} and \eqref{eq:NBLlimit}, we obtain
\begin{align}
\lim_{\Lambda\to\infty}\lim_{k\to0^+}N(\xi)
&=\lim_{\Lambda\to\infty}\Bigl[
\bigl(\tfrac12+R(\Lambda)\bigr)
+\bigl(\tfrac56-R(\Lambda)\bigr)\Bigr]\notag\\
&=\frac12+\frac56=\frac43.
\label{eq:Nexact}
\end{align}
The remainder cancels identically at each fixed $\Lambda$, and the limit $\Lambda\to\infty$ is taken only after the $k\to0^+$ limit at fixed $\Lambda$. This establishes the value stated in Theorem \ref{thm3.2}.

\medskip
Based on these results about finite electric energy, we summarize the following findings:

\begin{theorem}\label{thm3.2}
\begin{enumerate}
    \item[(i)] The two curves in Figure \ref{fig:0} intersect at $k\approx0.191424$, which indicates that the rational-function model becomes equivalent to the classical Born--Infeld model at this specific value, yielding the same energy function $N(\xi)$ and regularization radius $a_{\rm BI}=a_R\approx2.28\times10^{-13}$ cm. This equivalence occurs only in the electrostatic sector; for magnetic monopoles, \eqref{3.10} shows that the energy diverges when $k\approx0.191424$.
    \item[(ii)] As $k\to0^+$, \eqref{model} asymptotically approaches Maxwell theory. However, the limit of the integral representation \eqref{3.21} is \emph{not} obtained by simply interchanging the limit and the integral. The pointwise limit gives $\frac12$, while the boundary-layer contribution can be evaluated analytically to be $\frac56$. Adding the regular part $\frac12$ gives the genuine limit
\begin{align}
\lim_{\Lambda\to\infty}\lim_{k\to0^+}N(\xi)=\frac43
\Longrightarrow
\frac{\mathcal{E}}{4\pi}=\frac{4q^2}{3a_R}. \label{3.22}
\end{align}
Here the remainder $R(\Lambda)$ cancels between the regular and boundary-layer parts, and the limit is understood in the iterated sense $\lim_{\Lambda\to\infty}\lim_{k\to0^+}$. This result shows that the electric self-energy remains finite even in the limit of vanishing nonlinearity. Thus, electric energy is regularized by the perturbation parameter $k$, no matter how weak the perturbation.
\end{enumerate}
\end{theorem}

We now examine how the perturbation parameter $k$ affects the effective radius of the electric point charge. We first compare our model with the classical Born--Infeld theory, whose self-energy and effective radius satisfy\cite{born1933foundations, born1934foundations}
\begin{align}
    \frac{\mathcal{E}}{4\pi}\approx1.23605\cdot\frac{q^2}{a_{\rm BI}}, \quad a_{\rm BI}\approx2.28\times10^{-13}{\rm{cm}}.
\end{align}
{At fixed charge $q$ and fixed self-energy $\mathcal{E}$ (the rest mass of the point charge), we compare this Born--Infeld energy--radius relation with the energy--radius relation of our model obtained in \eqref{3.21}, and thereby define the calibrated effective radius of our model as}
\begin{align}
   a_{\rm eff}(k)\approx\frac{N(\xi)}{1.23605}\,a_{\rm BI}.\label{3.41b}
\end{align}
This calibrated radius is obtained by recalibrating $\beta$ for each $k$ so that the self-energy matches the Born--Infeld reference value. The intrinsic scale $a_R=q^{\frac12}\beta^{\frac14}$ does not depend on $k$ at fixed $q,\beta$; the $k$-dependence of $a_{\rm eff}(k)$ enters entirely through $N(\xi)$. In the following, we use $a_{\rm eff}(k)$ to quantify how increasing $k$ shrinks the effective radius.

\begin{table}[htbp]
    \centering
    \small
    \setlength{\tabcolsep}{3pt}
    \renewcommand{\arraystretch}{2}
    \begin{tabular}{c|c|c|c|c|c}
     \hline
    $k$&$\frac18$&$\frac14$&$\frac12$&1&2  \\
     \hline
    $N(\xi)$&1.26119&1.21683&1.15266&1.06667&0.96178\\
     \hline
    $a_{\rm eff}(k)=\frac{N(\xi)}{1.23605} a_{\rm BI}(\times10^{-13}{\rm{cm}})$&2.32637&2.24455&2.12618&1.96756&1.77409\\
     \hline
    \end{tabular}
    \caption{{Calibrated effective radius $a_{\rm eff}(k)\approx\frac{N(\xi)}{1.23605}a_{\rm BI}$ at fixed charge $q$ and fixed self-energy $\mathcal{E}$, obtained by recalibrating $\beta$ for each $k$.}}
    \label{table1}
\end{table}

\begin{figure}[htbp]
    \centering
    \includegraphics[width=0.5\linewidth]{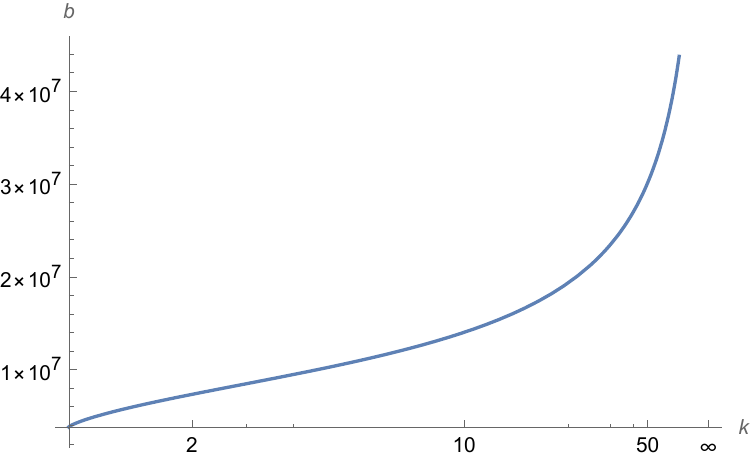}
    \caption{{The recalibrated Born parameter $b(k)=\beta(k)^{-\frac12}$ obtained from the calibrated effective radius $a_{\rm eff}(k)\approx N(\xi)a_{\rm BI}/1.23605$ together with $a_R=e^{\frac12}\beta^{\frac14}$. This is the value of $\beta$ required for each $k$ when the charge $q$ and the self-energy $\mathcal{E}$ are held fixed and the Born--Infeld energy reference is imposed.}}
    \label{fig:0.5}
\end{figure}

Moreover, by virtue of $a_{\rm eff}(k)$ in Table \ref{table1} and the electron charge $e=4.8032\times10^{-10}$, the recalibrated Born parameter $b(k)=\beta^{-\frac12}(k)$ required to keep the self-energy fixed also depends on $k$, as shown in Figure \ref{fig:0.5}. This $\beta(k)$ is the value obtained by matching the Born--Infeld self-energy reference at each $k$, and should be distinguished from the intrinsic scale $a_R=q^{\frac12}\beta^{\frac14}$ at fixed $\beta$.

Next, we study the distribution of electric energy. In view of \eqref{3.16}, we set $r=ca_{\rm eff}(k)$ with $c=1,2,3$, where $a_{\rm eff}(k)$ is the calibrated effective radius defined in Table \ref{table1}. Then $\xi$ takes values different from the limits in \eqref{3.17}, and the integration interval in \eqref{3.21} becomes $(\xi(c,k),1)$:
\begin{align}
    \frac{\mathcal{E}(c,k)}{4\pi}=H(\xi(c,k))\cdot\frac{q^2}{a_{\rm eff}(k)}=\frac{q^2}{a_{\rm eff}(k)}\int^1_{\xi(c,k)}\frac{(1+(2k-1)\xi)\left((2k^2-3k+1)\xi^2+(5k-2)\xi+1\right)}{8\xi^\frac34(\xi-1)((k-1)\xi+1)^2\sqrt{(1-\xi)^{-k-1}(1+(k-1)\xi)}}{\rm{d}}\xi,\label{3.24}
\end{align}
where $\xi(c,k)$ is determined by \eqref{3.16}. Using Table \ref{table1}, we show the energy distribution in Table \ref{table2}.

\begin{table}[htbp]
    \centering
    \small
    \setlength{\tabcolsep}{1pt}
    \renewcommand{\arraystretch}{2}
    \begin{tabular}{c|c|c|c|c|c|c|c|c|c|c|c|c}
     \hline
    $c=\frac{r}{a_{\rm eff}(k)},k$&$1,\frac14$&$2,\frac14$&$3,\frac14$&$1,\frac12$&$2,\frac12$&$3,\frac12$&$1,1$&$2,1$&$3,1$&$1,2$&$2,2$&$3,2$ \\
     \hline
$\xi(c,k)$&0.478180&0.058785&0.012195&0.372771&0.055687&0.012050&0.275508&0.050747&0.011774&0.193387&0.043834&0.011278\\
     \hline
    $\frac{\mathcal{E}(c,k)}{\mathcal{E}}$&0.606123&0.795183&0.863116&0.594492&0.784412&0.855583&0.576951&0.768295&0.844130&0.552236&0.745497&0.827529\\
    \hline
    \end{tabular}
    \caption{{Numerical results of \eqref{3.16} and the ratio $\frac{\mathcal{E}(c,k)}{\mathcal{E}}$. Here $r=ca_{\rm eff}(k)$, with $a_{\rm eff}(k)$ the calibrated effective radius of Table \ref{table1}. For fixed $c$ or $k$, stronger nonlinearity (larger $k$) reduces the fraction of energy contained within $a_{\rm eff}(k)$.}}
    \label{table2}
\end{table}

\begin{remark}
     In view of \eqref{3.21} and \eqref{3.24}, $\frac{\mathcal{E}(c,k)}{\mathcal{E}}$ is equivalent to $\frac{N(\xi(c,k))}{N(\xi)}$.
\end{remark} 
\medskip

We next consider the concentration of the free electric charge, given by
\begin{align}
q_{\rm{free}}=\frac{1}{4\pi}\int_{\mathbb{R}^3}\nabla\cdot\textbf{E}\,{\rm{d}}x=r^2E^r.
\end{align}
{We define $\mathcal{Q}=\frac{q_{\rm{free}}}{q}$; then \eqref{3.16} gives}
\begin{align}
    1=\frac{1+(k-1)(\frac{a_R}{r})^4\mathcal{Q}^2}{(1-(\frac{a_R}{r})^4\mathcal{Q}^2)^{k+1}}\mathcal{Q},\quad a_R=q^\frac12\beta^\frac14.\label{3.25}
\end{align}
Taking $r=ca_R$ with $c=1,2,3$, the concentration of electric charge is shown in Table \ref{table3}.

\begin{table}[htbp]
    \centering
    \small
    \setlength{\tabcolsep}{1pt}
    \renewcommand{\arraystretch}{2}
    \begin{tabular}{c|c|c|c|c|c|c|c|c|c|c|c|c}
     \hline
    $c=\frac r{a_R},k$&$1,\frac14$&$2,\frac14$&$3,\frac{1}{4}$&$1,\frac{1}{2}$&$2,\frac12$&$3,\frac12$&1,1&2,1&3,1&1,2&2,2&3,2  \\
     \hline
$\mathcal{Q}$&0.691506&0.969825&0.99387&0.610549&0.943925&0.987932&0.524889&0.901082&0.97659&0.439758&0.837467&0.955768\\
     \hline
    \end{tabular}
    \caption{{The ratio $\mathcal{Q}=q_{\rm{free}}/q$ describing the distribution of the prescribed electric charge, measured with respect to the intrinsic scale $a_R=q^{\frac12}\beta^{\frac14}$. Increasing $k$ weakens the charge concentration, indicating a more dispersed distribution within $r\le a_R$.}}
    \label{table3}
\end{table}

In Table \ref{table3}, an increase in $k$ leads to a weakening of charge concentration and a more dispersed distribution of charge within $r\le a_{R}(k)$, indicating that $k$ causes the charge to spread out over a larger region.

It is worth noting that, in the setting of weak perturbation, energy remains finite as shown in \eqref{3.22} within a unit effective radius, but the amount of electric point charge in the entire space is
\begin{align}
    q_{\rm{free}}=r^2E^r=r^2\cdot\sqrt{\frac{\xi}{\beta}}=\left(\frac{r}{a_R}\right)^2\sqrt{\xi}\,q.\label{qfreeQ}
\end{align}
In view of \eqref{3.16}, we have
\begin{align}
    \sqrt{\xi}=\left(\frac {a_R}r\right)^2\cdot\frac{(1-\xi)^{k+1}}{1+(k-1)\xi},\label{sqrtQ}
\end{align}
so that \eqref{qfreeQ} can be reverted to
\begin{align}
    q_{\rm{free}}=q\cdot\frac{(1-\xi)^{k+1}}{1+(k-1)\xi},\label{free}
\end{align}
giving rise to a field-dependent distribution of free charge. Moreover, for the two extreme states of the perturbation parameter $k$, \eqref{free} satisfies
\begin{align}
    \lim_{k\to0^+}q_{\rm{free}}=&\,q,\label{kto0}\\
    \lim_{k\to\infty}q_{\rm{free}}=&\,0.\label{ktoinfty}
\end{align}
\eqref{kto0} implies that the generalized rational-function theory approaches the prescribed point charge as $k\to0^+$. Moreover, in light of \eqref{3.22}, \eqref{kto0}, \eqref{ktoinfty} and Table \ref{table2}, an asymmetry between energy and free charge expressed by $\mathcal{E}\sim\frac{q^2}{a_R}$ emerges as $k\to\infty$: both energy and charge tend to $0$ throughout space. However, under weak perturbation ($k\to0^+$), after the free charge returns to the prescribed point charge $q$, the energy no longer diverges as in pure Maxwell theory but converges to  $\frac{\mathcal{E}}{4\pi}=\frac{4q^2}{3a_R}$. This phenomenon highlights the regularization effect of the perturbation parameter $k$: it resolves the problem of infinite electron self-energy while preserving the free charge $Q$ throughout space.

\begin{theorem}\label{thm:freecharge}
{For the electric point charge in the generalized rational-function model \eqref{model}, the free charge ratio $\mathcal{Q}=q_{\rm free}/q$ determined by \eqref{3.25} has the following properties:}
\begin{enumerate}
\item[(i)] {For any $k>0$, $\mathcal{Q}$ is uniquely determined by \eqref{3.25}. As $k$ increases, the charge concentration weakens and the distribution becomes more dispersed within $r\le a_R$, as shown in Table \ref{table3}.}
\item[(ii)] {In the two extreme limits, \eqref{kto0} and \eqref{ktoinfty} hold, so that $q_{\rm free}$ approaches the prescribed point charge $q$ as $k\to0^+$, while the free charge vanishes throughout space as $k\to\infty$.
\item[(iii)] Consequently, an asymmetry between energy and free charge emerges: as $k\to\infty$ both energy and charge tend to zero throughout space, whereas in the weak-perturbation limit $k\to0^+$ the free charge recovers the prescribed point charge $q$ while the self-energy remains finite, as given by \eqref{3.22}.}
\end{enumerate}
\end{theorem}

\begin{remark}
    It is worth noting that the two length scales introduced above play distinct roles. The intrinsic scale $a_R=q^{\frac12}\beta^{\frac14}$ is fixed by $q$ and $\beta$ and governs the charge distribution: the constitutive relation \eqref{3.16} depends on $r$ only through $(a_R/r)^4$, so the free charge ratio $\mathcal{Q}$ in \eqref{3.25} is naturally expressed in terms of $a_R$, as used in Table \ref{table3}. The calibrated effective radius $a_{\rm eff}(k)\approx N(\xi)a_{\rm BI}/1.23605$, defined at fixed $q$ and $\mathcal{E}$ by matching the Born--Infeld energy--radius relation, governs instead the energy distribution, so the energy fractions in Table \ref{table2} are measured with respect to $a_{\rm eff}(k)$. The two scales coincide only when $N(\xi)\approx1.23605$.
\end{remark}

At the end of this subsection, we compare the results we obtain with those in the literature.

On the one hand, reviewing the classical Born--Infeld model, the distribution of free charge and energy within a unit effective regularization ball accounts for approximately 70\% and 60\% of their total amounts, respectively \cite{yang2023mathematical}. For our model, we give an illustrative example at $k=\frac18$, for which the concentration of energy and free charge within the unit effective radius exceeds that of the classical Born--Infeld model.

\begin{table}[htbp]
    \normalsize
    \setlength{\tabcolsep}{2.5pt}
    \renewcommand{\arraystretch}{2}
    \centering
    \begin{tabular}{c|c|c|c}
     \hline
         $ $&$\xi(c,\frac18)$&$\frac{\mathcal{E}(c,\frac18)}{\mathcal{E}}$&$\mathcal{Q}$  \\
          \hline
         $r=a_{\rm eff}(k),c=1$&0.582653&0.613508&0.763317 \\
          \hline
         $r=2a_{\rm eff}(k),c=2$&0.060552&0.802085&0.984292 \\
          \hline
         $r=3a_{\rm eff}(k),c=3$&0.0122695&0.867890&0.996910 \\
         \hline
    \end{tabular}
    \caption{{For $k=\frac18$, the concentration of electric energy and free charge. Within the unit calibrated effective radius ($c=1$), the energy fraction exceeds that of the classical Born--Infeld model ($0.613508 > 0.611703$), and the free charge fraction exceeds $1/\sqrt2\approx0.7071$ with $0.763317 > 0.7071$.}}
    \label{table4}
\end{table}

On the other hand, the tunability of $k$ for the calibrated effective radius stands in sharp contrast to a Maxwell--Born--Infeld model \cite{liuyang2025maxwellborn}, where two weight parameters interpolate between the Maxwell and classical Born--Infeld Lagrangians. In that framework, the effective electron radius is bounded from below by the classical Born--Infeld value $a_{\rm BI}\approx2.28\times10^{-13}$ cm. However, for the generalized rational-function model \eqref{model}, we find that, at fixed charge $q$ and fixed self-energy $\mathcal{E}$, the calibrated effective radius $a_{\rm eff}(k)\approx\frac{N(\xi)}{1.23605}a_{\rm BI}$ decreases monotonically with $k$ and can be driven arbitrarily close to zero (Table \ref{table1}, Figure \ref{fig:0}), because $N(\xi)$ decreases monotonically with $k$. At the same time, the intrinsic scale $a_R=q^{\frac12}\beta^{\frac14}$ 
remains independent of $k$ when $q$ and $\beta$ are held fixed; the $k$-dependence of $a_{\rm eff}(k)$ arises solely from the recalibration of $\beta$ required to keep $\mathcal{E}$ fixed. This demonstrates that exponent-based perturbation achieves an extreme regularization capability inaccessible to linear interpolation schemes, provided that the comparison is made at fixed charge and fixed self-energy rather than at fixed $\beta$.

\subsection{An electrically charged black hole}\label{sec:electric}
In Section \ref{sec:electron}, we characterized the effective regularization scale in an electrostatic field and uncovered distinctive features of model \eqref{model} in the presence of an electric point charge. Now we turn to the macroscopic regime and consider an electrically charged black hole arising from the coupling between general relativity \eqref{2.5} and \eqref{model}.

At this juncture, $s=\frac{1}{2}(E^r)^2$. Solving the first constitutive equation of \eqref{2.3} yields
\begin{align}
E^r&=\frac{1}{\sqrt{\beta}}-\frac{k^{\frac{1}{k+1}}}{2\sqrt{\beta}}\left(\frac{r}{\beta^\frac14 q^\frac12}\right)^{\frac{2}{k+1}}+ {\rm O}\left(r^{\frac{4}{k+1}}\right), \ \ r\to0;\label{3.26}\\
E^r&=\frac{q}{r^2}-\frac{2k\beta q^3}{r^6}+\frac{(21k^2-3k)\beta^2q^5}{2r^{10}}+{\rm O}(r^{-14}),\ \ r\to\infty.\label{3.27}
\end{align}
Equation \eqref{3.27} is consistent with Coulomb's law. In light of \eqref{3.26} and \eqref{3.27}, we obtain the total free electric charge contained in $\mathbb{R}^3$:
\begin{align}
{q}_{\rm{free}}=\left(r^2E^r\right)^{r=\infty}_{r=0}=q,\label{qfreeq}
\end{align}
which is consistent with the prescribed charge $q$. Note that in \eqref{qfreeQ}-\eqref{ktoinfty} we focused on the $k$-dependence of the distribution of $q_{\rm{free}}$; in contrast, \eqref{qfreeq} gives the global free charge, independent of $k$.

To proceed, the Hamiltonian energy density \eqref{2.10} now reads
\begin{align}
&\mathcal{H}=\dfrac{q}{\sqrt{\beta}r^2}\left[1-\dfrac{k+1}{2k}k^{\frac{1}{k+1}}\left(\dfrac{r}{a}\right)^{\frac{2}{k+1}}+{\rm O}\left(r^{\frac{4}{k+1}}\right)\right],\quad r\to0,\label{3.29}\\
&\mathcal{H}=\dfrac{q^2}{2r^4}-\frac{k\beta q^4}{2r^8}+\frac{(7k^2-k)\beta^2 q^6}{4r^{12}}+\frac{(-109k^3+33k^2-2k)\beta^3 q^8}{12r^{16}} +{\rm O}(r^{-20}),\ \ r\to\infty.\label{3.30}
\end{align}
For any $k\in(0,\infty)$, we find that the following electric black hole energies are always finite:
\begin{align}
\frac{\mathcal{E}_{r\to0}}{4\pi}&=\frac{q}{\sqrt{\beta}}r-\frac{(k+1)^2}{2k(k+3)}k^{\frac{1}{k+1}} 
q^{\frac{k}{k+1}}\beta^{-\frac{k+2}{2k+2}}r^{\frac{k+3}{k+1}}+{\rm O}\left(r^{\frac{k+5}{k+1}}\right),\quad r\to0.\label{3.31}\\
\frac{\mathcal{E}_{r\to\infty}}{4\pi}&=\frac{q^2}{2r}-\frac{k\beta q^4}{10r^5}+\frac{(7k^2-k)\beta^2 q^6}{36r^9} + \frac{(-109k^3+33k^2-2k)\beta^3q^8}{156r^{13}} +{\rm O}(r^{-17}),\quad r\to\infty.\label{3.32}
\end{align}
Therefore, reviewing Section \ref{sec:magnetic}, although the energy of a monopole is finite only when $k>\frac14$, $k$ imposes no such restriction on the energy of an electric point charge. Owing to \eqref{3.31} and \eqref{3.32}, we obtain the corresponding charged black hole solutions:
\begin{align}
A(r)&=1-\frac{2G(M-\mathcal{E})}{r}-\frac{8\pi G q}{\sqrt{\beta}}+\frac{4\pi G(k+1)^2}{k+3}\,k^{-\frac{k}{k+1}}
q^{\frac{k}{k+1}}\beta^{-\frac{k+2}{2k+2}}r^{\frac{2}{k+1}}+{\rm O}\left(r^{\frac{4}{k+1}}\right),\ \ r\to0,\label{3.33}\\
A(r)&=1-\frac{2GM}{r}+\frac{4\pi Gq^2}{r^2}-\frac{4\pi Gk\beta q^4}{5r^6}+\dfrac{2\pi G(7k^2-k)\beta^2q^6}{9r^{10}}+{\rm O}(r^{-14}),\ \ r\to\infty,\ \ k>0.\label{3.34}
\end{align}
Referring to Section \ref{sec:magnetic}, before analyzing the singularity structure of the magnetic black holes, we demonstrated the validity of the asymptotic expansions by comparing them with the global numerical solution. For the electric black holes discussed in this section, we follow the same procedure and first verify whether the two asymptotic forms \eqref{3.33} and \eqref{3.34} accurately fit the full electric black hole solution in the respective limits $r\to 0$ and $r\to\infty$. However, the Hamiltonian of the electric black hole is not like that of the magnetic black hole, whose energy can be explicitly expressed in terms of $r$. Therefore, we continue to adopt the implicit function method ($\xi = \beta(E^r)^2$) as presented in Section \ref{sec:electron}. For convenience, we set $\beta=q=G=4\pi=M=1$, and by \eqref{3.21}, the exact electric black hole solution reads
\begin{align}
A_{\rm num}(r(\xi))=&1-\frac{2(1-\mathcal{E})\xi^\frac14(1+(k-1)\xi)^\frac12}{(1-\xi)^\frac{k+1}{2}}\notag\\
&+\frac{\xi^\frac14(1+(k-1)\xi)^\frac12}{(1-\xi)^\frac{k+1}{2}}\int^1_\xi\frac{(1+(2k-1)z)\left((2k^2-3k+1)z^2+(5k-2)z+1\right)}{4z^\frac34(1-z)((k-1)z+1)^2\sqrt{(1-z)^{-k-1}(1+(k-1)z)}}{\rm{d}}z,\,\xi\in[0,1).
\end{align}
where, by \eqref{3.15}, we have used 
\begin{align}
r(\xi)=\frac{(1-\xi)^\frac{k+1}2}{\xi^\frac14(1+(k-1)\xi)^\frac12}.
\end{align}
To proceed, we take $k=0.5$ (hence the total electric energy is $1.15266$ by Table \ref{table1}) as an example to give the following figure.
\begin{figure}[htbp]
    \centering
    \includegraphics[width=0.5\linewidth]{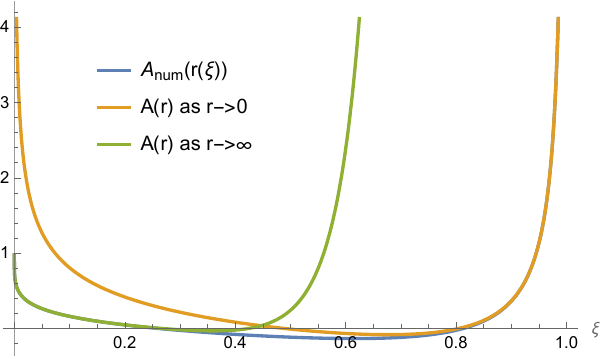}
    \caption{In the setting of an electric black hole, a plot of $A_{\rm num}(r)$ and \eqref{3.33}-\eqref{3.34}.}
    \label{fig:Anum2}
\end{figure}

Since $r$ and $\xi$ are inversely proportional by \eqref{3.20}, in Figure \ref{fig:Anum2}, when $\xi$ approaches $0$ ($r\to\infty$) or $1$ ($r\to0$), the asymptotic electric black hole solutions \eqref{3.33} and \eqref{3.34} can always well fit the exact electric black hole solution $A_{\rm num}(r(\xi))$. Therefore, we next analyze the trait of curvature singularity by \eqref{3.33}.

Inserting \eqref{3.33} into the Kretschmann curvature \eqref{3.13} gives
\begin{align}
K=&\frac{48G^2(M-\mathcal{E})^2}{r^6}+\frac{128\pi G^2q(M-\mathcal{E})}{\sqrt{\beta}r^5}+\frac{256\pi^2G^2q^2}{\beta r^4}\notag\\
&+\frac{64\pi G^2(1+k-k^2)(M-\mathcal{E})}{k+3}k^{-\frac{k}{k+1}}q^{\frac{k}{k+1}}\beta^{-\frac{k+2}{2k+2}}r^{-\frac{5k+3}{k+1}}+{\rm O}\left(r^{-\frac{4k+2}{k+1}}\right).\label{3.36}
\end{align}
Under the critical mass-energy condition $M=\mathcal{E}$, the Kretschmann curvature changes from $r^{-6}$ to $r^{-4}$, so the electrically charged black hole always possesses a relegated curvature singularity, and $k$ does not affect the nature of the curvature singularity. However, in Sections \ref{sec:horizon} and \ref{sec:energy}, we will see the significant influence of $k$ on event horizons and energy conditions.

We now compare our results with the general theorem established in \cite{Bronnikov2001}. Theorem 1 of \cite{Bronnikov2001} states: for nonlinear electrodynamics with a Lagrangian $L(s)$ having a Maxwell weak-field limit ($L\sim s$ as $s\to0$), coupled to general relativity, no static, spherically symmetric solution with a globally regular center and a nonzero electric charge ($q_e \neq 0$) exists. The theorem does \textbf{not} state that regular magnetic and singular electric solutions cannot coexist as distinct solutions of the same theory. In fact, as shown explicitly in Section 3 of \cite{Bronnikov2001}, regular magnetic monopole solutions do exist while electric counterparts remain singular. With this precise formulation, we now compare our results with Bronnikov's theorem.

\begin{theorem}\label{thm:Bronnikov}
For the generalized rational-function model \eqref{model} coupled to general relativity, the behavior of electrically and magnetically charged solutions relative to Bronnikov's theorem \cite{Bronnikov2001} is as follows:
\begin{enumerate}
    \item[(i)]  For $k\ge1$, the magnetic center is regularized (Theorem \ref{thm3.1}) while the electric center remains singular \eqref{3.36}. This is fully consistent with Bronnikov's theorem: the theorem excludes regular electric centers, while regular magnetic centers are permitted.
    \item[(ii)]  For $\frac14<k<1$, both magnetic and electric black holes possess singular centers (the magnetic singularity relegated, the electric singularity persistent). Bronnikov's theorem remains applicable throughout this regime (since the electric center is never regular), and both types of solutions can coexist.
    \item[(iii)]  For $0<k\le\frac14$, magnetic solutions are precluded by energy divergence \eqref{3.10}, leaving the electric black hole as the only valid charged solution. This is a separate physical consequence of the model and does not affect the validity or applicability of Bronnikov's theorem.
\end{enumerate}
Thus, the parameter $k$ determines the degree of singularity regularization in the magnetic sector, while the electric sector remains singular for all $k>0$; our results are in full agreement with Bronnikov's theorem across all parameter ranges.
\end{theorem}

\section{Event horizon structure and multiplicity}\label{sec:horizon}

In this section, we analyze the existence and multiplicity of event horizons for electrically and magnetically charged black holes in the rational-function model \eqref{model}. Note that $A(r)$ and $rA(r)$ have the same zero point when $r>0$, so we first study the monotonicity of $rA(r)$ and classify the horizon structures by perturbation parameter $k$, mass--energy conditions, black hole mass $M$ and field strength parameter $\beta$.

\subsection{Electric black hole}

For the electric black hole with $s=\frac{1}{2}(E^r)^2$ and $\mathcal{B}^r=0$, the metric function is given by \eqref{2.8} and \eqref{2.9}. Using \eqref{rr}, we compute the derivative
\begin{align}
\frac{{\rm d}(rA(r))}{{\rm d}r}
&= 1 - 8\pi G r^2 \mathcal{H}(r) \notag\\
&= 1 - \frac{8\pi G q}{\sqrt{\beta}} \cdot \mathcal{A}(\xi; k),
\end{align}
where $\xi = \beta(E^r)^2 \in [0,1)$ and 
\begin{align}
\mathcal{A}(\xi;k)=\frac{\xi+(2k-1)\xi^2}{2\sqrt{\xi}(1+(k-1)\xi)}=\frac{\sqrt{\xi}+(2k-1)\xi^{\frac32}}{2(1+(k-1)\xi)}.
\end{align}

We now establish the range of $\mathcal{A}(\xi; k)$. A direct computation gives
\begin{align}
\frac{\partial\mathcal{A}}{\partial\xi} = \frac{1 + (5k-2)\xi + (2k-1)(k-1)\xi^2}{4\xi^{\frac12}(1+(k-1)\xi)^2}.
\end{align}
For $k>0$ and $\xi\in[0,1)$, the numerator satisfies
\begin{align}
1 + (5k-2)\xi + (2k-1)(k-1)\xi^2 > 0,
\end{align}
since at $\xi=0$ it equals $1$, and for $\xi\in(0,1)$ any negative contribution from $5k-2$ (when $k<\frac25$) is compensated by the positive $(2k-1)(k-1)\xi^2$ term (note that $(2k-1)(k-1)>0$ for $k\in(0,\frac12)\cup(1,\infty)$, and for $k\in[\frac12,1]$ we have $5k-2\ge \frac12>0$). Hence $\mathcal{A}'(\xi)>0$, and $\mathcal{A}(\xi;k)$ is strictly increasing. Its limiting values are
\begin{align}
\lim_{\xi\to0} \mathcal{A}(\xi; k) = 0,\quad
\lim_{\xi\to1} \mathcal{A}(\xi; k) =1.
\end{align}
Thus, for all $k>0$ and $\xi\in[0,1)$,
\begin{align}
0 \le \mathcal{A}(\xi; k) < 1.
\end{align}
Consequently, the monotonicity of $rA(r)$ is controlled entirely by the sign of $1-{8\pi G q}/{\sqrt{\beta}}$:
\begin{align}
1-\frac{8\pi G q}{\sqrt{\beta}}<(rA(r))'\le 1.
\end{align}

We now classify the event horizons according to the value of $1-{8\pi G q}/{\sqrt{\beta}}$.

First of all, if $1 \ge{8\pi G q}/{\sqrt{\beta}}$, $(rA(r))' > 0$ for all $r>0$, so $rA(r)$ is strictly increasing on $(0,\infty)$. Its infimum as $r\to0$ is obtained from \eqref{3.33}:
\begin{align}
\inf_{r>0} rA(r) = \lim_{r\to0} rA(r) = -2G(M-\mathcal{E}),
\end{align}
where $\mathcal{E}$ is the total electric energy given by \eqref{3.21}. Hence:
\begin{enumerate}
\item If $M < \mathcal{E}$, then $rA(r) \to 2G(\mathcal{E}-M) > 0$ as $r\to0$, and $rA(r) > 0$ for all $r>0$. No event horizon exists, and the singularity at $r=0$ is naked.
\item If $M = \mathcal{E}$, then $\lim_{r\to0} rA(r) = 0$, attained only at $r=0$. This corresponds to a naked singularity.
\item If $M > \mathcal{E}$, then $rA(r) \to -2G(M-\mathcal{E}) < 0$ as $r\to0$ and $rA(r) \to +\infty$ as $r\to\infty$. By continuity, there exists exactly one event horizon.
\end{enumerate}

Now we provide some concrete figures to show these traits. For convenience, we set $4\pi=G=q=1$ and $\beta=16$ (hence $rA(r)$ is monotone increasing). Note that the Hamiltonian energy density \eqref{3.18} is expressed in an implicit form, so we study the number of event horizons by defining $I(\xi):=r(\xi)A(r(\xi))$, where by \eqref{3.16} we have
\begin{align}
r(\xi)=\frac{2(1-\xi)^\frac{k+1}{2}}{\xi^\frac14(1+(k-1)\xi)^\frac12},\quad \dfrac{{\rm d}r(\xi)}{{\rm d}\xi}= -\frac{(1-\xi)^{\frac{k-1}{2}}\left[1 + (5k-2)\xi + (2k^2-3k+1)\xi^2\right]}{2\,\xi^{\frac54}(1+(k-1)\xi)^{\frac32}},
\end{align}
 {such that}
\begin{align}
I(\xi)=\frac{2(1-\xi)^\frac{k+1}{2}}{\xi^\frac14(1+(k-1)\xi)^\frac12}-2(M-\mathcal{E})-\int^1_\xi\frac{(1+(2k-1)z^2)\left[1+(5k-2)z+(2k^2-3k+1)z\right]}{8z^\frac34(1+(k-1)z)^\frac52(1-z)^\frac{1-k}{2}}{\rm d}z.
\end{align}
We take $k=0.1,1,10$ and $2(M-\mathcal{E})=0,\pm1$ in above equation to illustrate the relation between mass-energy conditions and existence of event horizons.
\begin{figure}[H]
    \centering
    \begin{minipage}{0.45\textwidth}
        \centering
        \includegraphics[width=\linewidth]{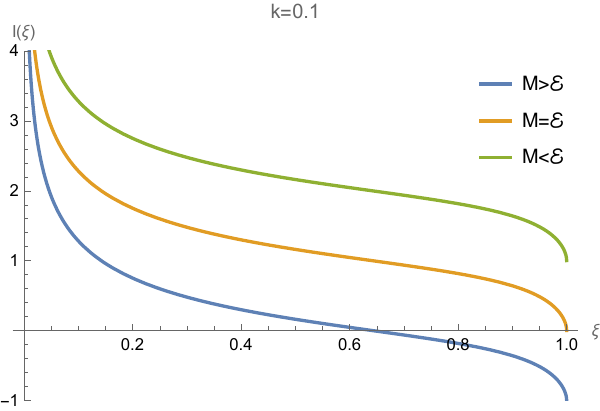}
    \end{minipage}
    \hfill
    \begin{minipage}{0.45\textwidth}
        \centering
        \includegraphics[width=\linewidth]{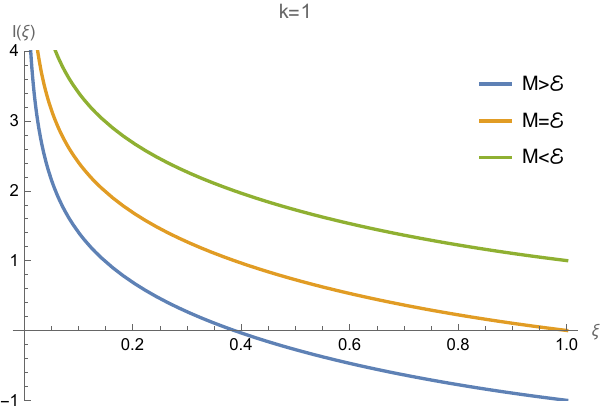}
    \end{minipage}
    \hfill
    \begin{minipage}{0.45\textwidth}
        \centering
        \includegraphics[width=\linewidth]{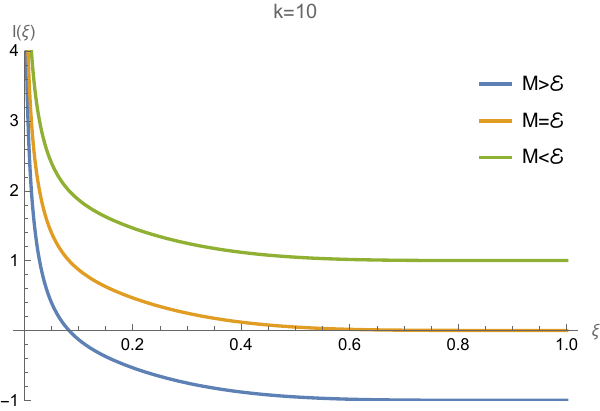}
    \end{minipage}
    \caption{Three plots about the existence of event horizons for the electrically charged black hole with $1>{8\pi G}/{\sqrt{\beta}}$. We can observe that an event horizon will only appear when $M>\mathcal{E}$; otherwise, there will be no event horizon. These plots show the results that correspond to the theoretical conclusions presented earlier.}
    \label{fig:combined1}
\end{figure}

In particular, if $1={8\pi G}/{\sqrt{\beta}}$ ($\beta=4$ and $4\pi=G=q=1$), then $rA(r)$ is still monotone increasing and the function $I(\xi)$ is rewritten as
\begin{align}
I(\xi)=\frac{\sqrt{2}(1-\xi)^\frac{k+1}{2}}{\xi^\frac14(1+(k-1)\xi)^\frac12}-2(M-\mathcal{E})-\int^1_\xi\frac{(1+(2k-1)z)\left[1+(5k-2)z+(2k^2-3k+1)z^2\right]}{4\sqrt{2}z^\frac34(1-z)^\frac{1-k}{2}(1+(k-1)z)^\frac52}{\rm d}z,
\end{align}
which can also produce the same properties of the existence of event horizons as shown in Figure \ref{fig:combined1} and is consistent with the theoretical conclusions about mass-energy conditions. 

Therefore, we can observe that the setting of parameters plays a crucial role in determining the existence of the event horizon. This influence is also applicable to the subsequent analysis. We emphasize that this section focuses more on theoretical derivation. The results obtained can cover a wide range of parameter conditions. Therefore, in the following text, we will not draw diagrams to analyze the impact of parameters on the existence and quantity of event horizons one by one.

On the other hand, if $1<{8\pi G q}/{\sqrt{\beta}}$,  $rA(r)$ is not monotonic; it possesses a unique minimum at some $r = r_0 \in (0,\infty)$, decreasing on $(0,r_0)$ and increasing on $(r_0,\infty)$. The existence of horizons is determined by the sign of $r_0A(r_0)$ together with the asymptotic behavior:
\begin{align}
rA(r) \to +\infty \;\; (r\to\infty),\quad
rA(r) \to -2G(M-\mathcal{E}) \;\; (r\to0).
\end{align}
We summarize the conclusion about the number of event horizons in the following table.
\begin{table}[htbp]
\centering
\caption{Horizon classification for the electric black hole when $1 < \frac{8\pi G q}{\sqrt{\beta}}$.}
\renewcommand{\arraystretch}{1.5}
\begin{tabular}{c|c|c}
 \hline
$r_0A(r_0)$ & Mass--energy condition & Number of horizons \\
 \hline
$=0$ & $M < \mathcal{E}$ & 1 at $r_0$ \\
$=0$ & $M \ge \mathcal{E}$ & unphysical \\
 \hline
$<0$ & $M < \mathcal{E}$ & 2 (inner and outer) \\
$<0$ & $M = \mathcal{E}$ & 1 \\
$<0$ & $M > \mathcal{E}, r_0A(r_0) < -2G(M-\mathcal{E})$ & 1 \\
$<0$ & $M > \mathcal{E}, r_0A(r_0) \ge -2G(M-\mathcal{E})$ & unphysical  \\
 \hline
$>0$ & $M \ge \mathcal{E}$ & unphysical \\
$>0$ & $M< \mathcal{E},\; r_0A(r_0) < -2G(M-\mathcal{E})$ & 0 (naked singularity) \\
$>0$ & $M< \mathcal{E},\; r_0A(r_0) \ge -2G(M-\mathcal{E})$ & unphysical \\
 \hline
\end{tabular}
\label{tab:electric}
\end{table}

\begin{remark}
In Table \ref{tab:electric}, the horizonless cases with $1 < 8\pi G q/\sqrt{\beta}$ fall into two classes.
\begin{enumerate}
\item Unphysical: It is known that $r_0$ is the minimum point of the function $rA(r)$. When the values near the origin are less than or equal to $r_0A(r_0)$, the function $rA(r)$ does not satisfy the monotonic decreasing property in the interval $(0,r_0)$, so in this table, we mark this kind of situation as “unphysical". 

\item  Genuine naked singularity: The function $rA(r)$ decreases from $0$ to $r_0$ and increases on $(r_0,\infty)$, exhibiting physically reasonable monotonicity. No horizon forms because the minimum remains strictly positive, yet this is a physically admissible naked singularity.
\end{enumerate}
\end{remark} 

\subsection{Magnetic black hole}\label{sec3.2}

For the magnetically charged black hole with $k>\frac14$, the metric function is given by
\begin{align}
    rA(r)=r-2G(M-\mathcal E)-4\pi G\int_0^r \frac{g^2\rho^{4k-2}}{(\rho^4+\beta g^2)^k}{\rm d}\rho,\label{rAmagnetic}
\end{align}
its derivative is
\begin{align}
\frac{{\rm d}(rA(r))}{{\rm d}r}=1-\frac{4\pi Gg^2r^{4k-2}}{(r^4+\beta g^2)^k},\quad \frac{{\rm d}^2(rA(r))}{{\rm d}r^2}=-\frac{8\pi Gg^2r^{4k-3}\left[(2k-1)\beta g^2-r^4\right]}{(r^4+\beta g^2)^{k+1}}.\label{4.10}
\end{align}
Using the asymptotic expansions \eqref{3.11}-\eqref{3.12}, we obtain the endpoint behaviors:
\begin{align}
rA(r) \to +\infty \;\; (r\to\infty),\quad
rA(r) \to -2G(M-\mathcal{E}) \;\; (r\to0),
\end{align}
where $\mathcal{E}$ is the total magnetic energy given by \eqref{3.10}. Thus:
\begin{align}
\lim_{r\to0} rA(r) =
\begin{cases}
-2G(M-\mathcal{E})<0, & M>\mathcal{E},\\
0^+, &M=\mathcal{E},\\
-2G(M-\mathcal{E})>0, & M<\mathcal{E}.
\end{cases}\label{4.16}
\end{align}

Now, we analyze the existence and quantity of event horizons based on \eqref{4.10}-\eqref{4.16}. Here are three cases.

\medskip

\textbf{Case 1: $\frac14<k<\frac12$}

The function $rA(r)$ has a minimum point (say $r_0$) since $(rA(r))'\in(-\infty,1)$. The results are summarized as follows.
\begin{table}[htbp]
\centering
\caption{Horizon classification for the magnetic black hole when $\frac14<k<\frac12$.}
\renewcommand{\arraystretch}{1.5}
\begin{tabular}{c|c|c}
 \hline
$r_0A(r_0)$ & Mass--energy condition & Number of horizons \\
 \hline
$>0$ & $M<\mathcal{E}$, $r_0A(r_0)\ge-2G(M-\mathcal{E})$ & unphysical \\
$>0$ & $M<\mathcal{E}$, $r_0A(r_0)<-2G(M-\mathcal{E})$ & 0 \\
$>0$ & $M\ge\mathcal{E}$ & unphysical \\
 \hline
$=0$&$M\ge\mathcal{E}$ &unphysical\\
$=0$&$M<\mathcal{E}$ & 1 at $r_0$\\
 \hline
$<0$ & $M < \mathcal{E}$ & 2 (inner and outer) \\
$<0$ & $M = \mathcal{E}$ & 1 \\
$<0$ & $M > \mathcal{E},\; r_0A(r_0) < -2G(M-\mathcal{E})$ & 1 \\
$<0$ & $M > \mathcal{E},\; r_0A(r_0) \ge -2G(M-\mathcal{E})$ & unphysical  \\
 \hline
\end{tabular}
\label{tab:magnetic1}
\end{table}

\medskip

\textbf{Case 2: $k=\frac12$}

For this special case, $(rA(r))'$ now gives us
\begin{align}
\frac{{\rm d}(rA(r))}{{\rm d}r}=1-\frac{4\pi Gg^2}{(r^4+\beta g^2)^\frac12},
\end{align}
which is monotone increasing with respect to $r$ and satisfies $(rA(r))'\in(1-{4\pi Gg}/{\sqrt{\beta}},1)$, such that this case possesses several situations.
\begin{enumerate}
    \item  {As $1\ge{4\pi Gg}/{\sqrt{\beta}}$, the function $rA(r)$ is monotone increasing. In view of \eqref{4.10}-\eqref{4.16}, there is one event horizon when $M>\mathcal{E}$ and no event horizon as $M\le\mathcal{E}$;}
    \item  {As $1<{4\pi Gg}/{\sqrt{\beta}}$, $rA(r)$ has a minimum value point, and the number of event horizons it possesses is the same as that given in Table \ref{tab:magnetic1}.}
\end{enumerate}

\medskip

\textbf{Case 3: $k>\frac12$}

For this case, the derivative $(rA(r))':= f(r)$ has a minimum at $r_{\min}=[(2k-1)\beta g^2]^{\frac14}$, with minimum value
\begin{align}
f_{\min}=1-\frac{4\pi Gg(2k-1)^{k-\frac12}}{(2k)^k\sqrt{\beta}}.
 \end{align}
 {The function $f(r)$ decreases on $(0,r_{\min})$ and increases on $(r_{\min},\infty)$. The endpoint behaviors are}
\begin{align}
\lim_{r\to0^+}f(r)=1^-,\quad\lim_{r\to\infty}f(r)=1^-.
\end{align}
The number of zeros of $f(r)$, and hence the number of extrema of $rA(r)$, is determined by the sign of $f_{\min}$. In the following  we present a more detailed classification of the existence of event horizons. Besides, we define the critical gravitational constant as
\begin{align}
G_c\equiv\frac{(2k)^k\sqrt{\beta}}{4\pi g(2k-1)^{k-\frac12}}.
\end{align}
\medskip

\textbf{Subcase 3.1: $f_{\min}>0$ ($G<G_c$)}

In this regime, $f(r)>0$ for all $r>0$, so $rA(r)$ is strictly increasing on $(0,\infty)$. From \eqref{4.16},
\begin{align}
  \lim_{r\to0^+} rA(r) = -2G(M-\mathcal{E}), \quad \lim_{r\to\infty} rA(r) = +\infty.\label{4.21}
\end{align}
Therefore: on the one hand, if $M>\mathcal{E}$: exactly one event horizon; on the other hand, if $M\le\mathcal{E}$: no event horizon.

\medskip

\textbf{Subcase 3.2: $f_{\min}=0$ ($G=G_c$)}

Here $f(r)\ge0$ for all $r>0$, with equality only at $r=r_{\min}$. Thus $rA(r)$ is strictly increasing except for a stationary inflection point at $r_{\min}$. The horizon count is the same as in Subcase 3.1.

\medskip

\textbf{Subcase 3.3: $f_{\min}<0$ ($G>G_c$)}

In this case, $f(r)$ has two distinct zeros, denoted $r_a$ and $r_b$, satisfying
\begin{align}
    f(r_a)=f(r_b)=0, \quad r_a<r_{\min}<r_b.
\end{align}
 {Consequently, $rA(r)$ has a local maximum at $r_a$ and a local minimum at $r_b$. Define}
\begin{align}
    \Phi_a\equiv r_aA(r_a), \quad \Phi_b \equiv r_bA(r_b),
\end{align}
which satisfy $\Phi_b<\Phi_a$. The endpoint values are given by \eqref{4.21}. The horizon structure is classified according to the signs of $\Phi(0^+)$, $\Phi_a$, and $\Phi_b$, as summarized in Table \ref{tab:magnetic3}.

\begin{table}[htbp]
\centering
\caption{Horizon classification for the magnetic black hole when $k>\frac12$ and $G>G_c$ ($f_{\min}<0$).}
\renewcommand{\arraystretch}{1.5}
\begin{tabular}{c|c|c}
 \hline
Mass--energy condition & Conditions on extrema & Number of horizons \\
 \hline
\multirow{3}{*}{$M>\mathcal{E}$} 
& $\Phi_b>0$ & 1 \\
& $\Phi_b=0$ & 2 (one at $r_b$, one inner) \\
& $\Phi_b<0<\Phi_a$ & 3 \\
& $\Phi_a=0$ & 2 (one at $r_a$, one outer) \\
& $\Phi_a<0$ & 1 \\
 \hline
\multirow{3}{*}{$M=\mathcal{E}$} 
& $\Phi_b>0$ & 0 \\
& $\Phi_b=0$ & 1 (at $r_b$) \\
& $\Phi_b<0<\Phi_a$ & 2 (one inner, one outer) \\
& $\Phi_a\le0$ & unphysical \\
\hline
\multirow{3}{*}{$M<\mathcal{E}$} 
& $\Phi_b>0$ & 0 \\
& $\Phi_b=0$ & 1 (at $r_b$) \\
& $\Phi_b<0<\Phi_a$ & 2 (one inner, one outer) \\
& $\Phi_a\le0$ & unphysical\\
\hline
\end{tabular}
\label{tab:magnetic3}
\end{table}

\begin{figure}[htbp]
    \centering
    \includegraphics[width=0.5\linewidth]{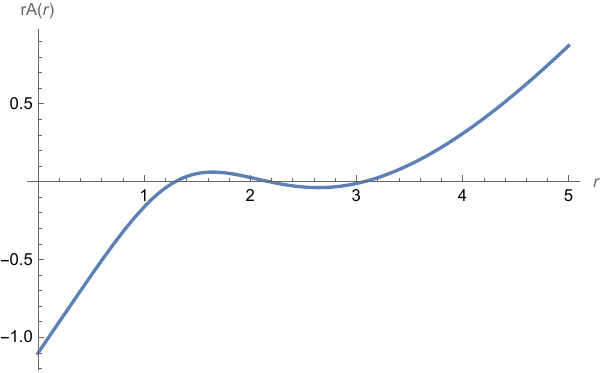}
    \caption{{The function $rA(r)$ for the magnetically charged black hole with $4\pi=G=\beta=1$, $g=3$, $\mathcal{E}\approx2.408$, $k=\frac32$, and $M=2.96$. The curve exhibits the characteristic “rise--fall--rise” profile and crosses zero three times, such that the magnetic black hole has 3 event horizons. This confirms the three-horizon configuration summarized in Table \ref{tab:magnetic3} for conditions $M>\mathcal E$ and $\Phi_b<0<\Phi_a$.}}
    \label{fig:3horizons}
\end{figure}

It is worth noting that Table \ref{tab:magnetic3} admits a configuration with three horizons when $M>\mathcal E$ and $\Phi_b<0<\Phi_a$. While three-horizon black holes are atypical in the Reissner--Nordström framework, they are a known feature of nonlinear electrodynamics coupled to gravity: \cite{vrba2019three} demonstrated the possibility of solutions containing three horizons in generic magnetically charged nonlinear electrodynamics black holes, and \cite{gao2021many} constructed exact three-horizon solutions with an  extended Maxwell Lagrangian. This structure arises naturally in our model from the “rise--fall--rise” profile of $rA(r)$ when the local minimum $\Phi_b$ lies below zero while the local maximum $\Phi_a$ remains positive. It is therefore instructive to illustrate this three-horizon configuration explicitly within our model. For definiteness, we set $4\pi=G=\beta=1$, $g=3$, $k=\frac32$ (which satisfies $k>\frac12$), and $M=2.96$. These choices ensure $f_{\min}<0$, and the total magnetic energy \eqref{total magnetic energy} is given in terms of the Beta function by
\begin{align}
\mathcal E=\frac{3^{\frac32}}{8}\,B\!\left(\frac54,\frac14\right)\approx2.408,
\end{align}
{so that}
\begin{align}
\lim_{r\to0+}rA(r)=-2G(M-\mathcal E)\approx-1.104<0.
\end{align}
With these parameters, the function $rA(r)$ expressed by \eqref{rAmagnetic} reduces to
\begin{align}
rA(r)=r-2(M-\mathcal E)-\int_0^r
\frac{9\rho^{4}}{\left(\rho^4+9\right)^{\frac32}}{\rm d}\rho,
\end{align}
with $\mathcal E$ as given above. Hence, the corresponding behavior of $rA(r)$ is displayed in Figure \ref{fig:3horizons}.

To end up this section, we summarize the main results in the following theorem.

\begin{theorem}\label{thm:horizon}
For \eqref{model} coupled to general relativity in a static, spherically symmetric spacetime:
\begin{enumerate}
\item[(i)] {Electric black hole:} The monotonicity of $rA(r)$ is governed by the sign of $1 - 8\pi G q/\sqrt{\beta}$. When $1 \ge 8\pi G q/\sqrt{\beta}$, $rA(r)$ is strictly increasing and the number of horizons is determined solely by the mass--energy relation: one horizon for $M>\mathcal{E}$, none otherwise. When $1 < 8\pi G q/\sqrt{\beta}$, $rA(r)$ possesses a unique minimum, and the horizon structure is classified in Table \ref{tab:electric}.
\item[(ii)] Magnetic black hole ($k>\frac14$):
 {For the magnetically charged black hole, the metric function and its derivatives are given by \eqref{4.10}, with endpoint behaviors \eqref{4.16}. The horizon structure depends on $k$ as follows:}
\begin{itemize}
    \item  {$\frac14<k<\frac12$: $rA(r)$ has a unique minimum. The classification is given in Table \ref{tab:magnetic1}.}
    \item  {$k=\frac12$: $(rA(r))'$ is strictly increasing with range $(1-4\pi G g/\sqrt{\beta},\,1)$. If $1 \ge 4\pi G g/\sqrt{\beta}$, $rA(r)$ is monotone increasing, yielding one horizon for $M>\mathcal{E}$ and none otherwise. If $1 < 4\pi G g/\sqrt{\beta}$, the classification follows Table \ref{tab:magnetic1}.}
    \item  {$k>\frac12$: Let $f(r):=(rA(r))'$. Then $f$ attains its minimum at $r_{\min}=[(2k-1)\beta g^2]^{\frac14}$ with}
    \begin{align}
    f_{\min}=1-\frac{4\pi G g (2k-1)^{k-\frac12}}{(2k)^k \sqrt{\beta}},\quad
    G_c\equiv\frac{(2k)^k \sqrt{\beta}}{4\pi g (2k-1)^{k-\frac12}}.\notag
    \end{align}
     {If $G\le G_c$, $rA(r)$ is strictly increasing (with a stationary inflection point when $G=G_c$), yielding one horizon for $M>\mathcal{E}$ and none otherwise. If $G>G_c$, $f(r)$ has two zeros $r_a$ and $r_b$; $rA(r)$ has a local maximum at $r_a$ and a local minimum at $r_b$. The classification is given in Table \ref{tab:magnetic3}.}
\end{itemize}
\end{enumerate}
\end{theorem}

\section{Geodesic completeness of the central singularity}\label{sec:geodesic}

The Kretschmann scalar analysis in Sections \ref{sec:magnetic} and \ref{sec:electric} provides a coordinate-invariant characterization of the curvature divergence at $r=0$. However, as emphasized by the Hawking--Penrose singularity theorems \cite{hawking1970singularities,hawking2023large}, the physical criterion for a genuine spacetime singularity is geodesic incompleteness: the existence of timelike or null geodesics that cannot be extended beyond a finite affine parameter. In this subsection, we complement the algebraic curvature classification with a dynamical diagnostic: we examine whether radial geodesics reach $r=0$ in finite or infinite affine/proper time. This analysis provides dynamical evidence for singularity regularization, but it does not by itself constitute a rigorous proof of geodesic completeness of the full spacetime, which would require a maximal extension or a demonstration of inextendibility of all incomplete geodesics \cite{hawking2023large,clarke1976spacetime}. We emphasize this distinction following the standard definition of geodesic incompleteness \cite{hawking2023large}.

For the static spherically symmetric metric \eqref{static}, the geodesic Lagrangian for a test particle takes the standard form
\begin{align}
\mathcal{L} = \frac{1}{2}g_{\mu\nu}\dot{x}^\mu\dot{x}^\nu
      = \frac{1}{2}\left[-A(r)\dot{t}^2 + \frac{\dot{r}^2}{A(r)} + r^2\dot{\theta}^2 + r^2\sin^2\theta\,\dot{\phi}^2\right],
\end{align}
where dots denote derivatives with respect to an affine parameter $\lambda$ (which may be identified with proper time $\tau$ for timelike geodesics). Restricting to radial motion ($\dot{\theta}=\dot{\phi}=0$) and using the conservation of energy $E\equiv A(r)\dot{t}$ arising from the timelike Killing vector $\partial_t$, we obtain the first integral
\begin{align}
\dot{r}^2 = E^2 + \epsilon A(r),\label{eq:geodesic1}
\end{align}
where $\epsilon=0$ for null geodesics and $\epsilon=-1$ for timelike geodesics. The parameter $E$ is the conserved energy per unit mass (for timelike geodesics) or the energy parameter (for null geodesics). A geodesic reaches $r=0$ in finite affine parameter if and only if the integral
\begin{align}
\Delta\lambda =\int_{r_0}^{0}\frac{{\rm d}r}{\sqrt{E^2+\epsilon A(r)}}\label{eq:geodesic2}
\end{align}
converges for some finite $r_0>0$. We now analyze this integral for the two classes of charged black holes.

\subsection{Null geodesics ($\epsilon=0$)}

For null radial geodesics, \eqref{eq:geodesic1} reduces to $\dot{r}^2=E^2$, so $\dot{r}=\pm E$. The affine parameter required to reach $r=0$ from $r_0$ is
\begin{align}
\Delta\lambda=\int_{r_0}^{0}\frac{{\rm d}r}{E}=-\frac{r_0}{E},
\end{align}
which is finite for any finite $r_0$ and $E\neq0$. Therefore, radial null geodesics always reach $r=0$ in finite affine parameter, regardless of the detailed form of $A(r)$ (provided the geodesic exists up to that point).  {Consequently, if $r=0$ is a boundary of the spacetime manifold, it is null-geodesically incomplete in the standard sense, namely, the affine parameter has a finite upper bound and the geodesic cannot be extended beyond that point \cite{hawking2023large}.}

\subsection{Timelike geodesics ($\epsilon=-1$)}

For timelike radial geodesics, \eqref{eq:geodesic1} gives $\dot{r}^2=E^2-A(r)$, and the proper time to reach $r=0$ is
\begin{align}
\Delta\tau=\int_{r_0}^{0}\frac{{\rm d}r}{\sqrt{E^2-A(r)}}.\label{eq:timelike}
\end{align}
The convergence of this integral as $r\to0^+$ is determined by the near-origin behavior of $A(r)$, which we now examine separately for the magnetic and electric cases.

\paragraph{Magnetic case.}
For the magnetically charged black hole, the near-origin expansion \eqref{3.12} gives
\begin{align}
A(r)= 1-\frac{2G(M-\mathcal{E})}{r}-\frac{4\pi G}{(4k-1)\beta^k g^{2k-2}}r^{4k-2}+{\rm O}(r^{4k+2}),\quad r\to0,
\end{align}
where $\mathcal{E}$ is the total magnetic energy given by \eqref{3.10} and $k>\frac14$ is assumed. We distinguish two cases.

\begin{enumerate}
\item \textit{Case $M\neq\mathcal{E}$:} The $r^{-1}$ term dominates as $r\to0$. For $M>\mathcal{E}$,
\begin{align}
E^2-A(r)\simeq E^2+\frac{2G(M-\mathcal{E})}{r},
\end{align}
so the integrand in \eqref{eq:timelike} behaves as $\sqrt{r/(2G(M-\mathcal{E}))}\sim r^{\frac12}$. Since the exponent $\frac12>-1$, the integral converges. Thus, timelike geodesics reach $r=0$ in finite proper time.
\item \textit{Case $M=\mathcal{E}$:} The $r^{-1}$ term vanishes, leaving
\begin{align}
A(r) \simeq1-\frac{4\pi G}{(4k-1)\beta^k g^{2k-2}}r^{4k-2},\quad r\to0.
\end{align}
Then $E^2-A(r)\simeq E^2-1+Cr^{4k-2}$, where $C=4\pi G/[(4k-1)\beta^kg^{2k-2}]>0$. Two subcases arise:
\begin{itemize}
\item If $E\neq1$, then $E^2-A(r)\to E^2-1\neq0$, so the integrand tends to a constant and the integral converges.
\item If $E=1$ (the critical case of a particle released from rest at infinity), then
\begin{align}
E^2-A(r)\simeq Cr^{4k-2},
\end{align}
so the integrand scales as $r^{1-2k}$. The integral converges if $1-2k>-1$, i.e. $k<1$, and diverges if $1-2k\le -1$, i.e. $k\ge1$. Therefore:
\begin{itemize}
\item For $\frac14<k<1$: $r=0$ is reached in finite proper time (relegated singularity).
\item For $k=1$: the integral diverges logarithmically.
\item For $k>1$: the integral diverges as a power law.
\end{itemize}
Thus, for $k\ge1$, the $E=1$ timelike geodesic requires infinite proper time to reach $r=0$. Together with the finiteness of the Kretschmann scalar under the critical condition $M=\mathcal{E}$ (Theorem \ref{thm3.1}), this provides strong dynamical evidence for a regularized center. In the standard terminology of spacetime singularities \cite{hawking2023large}, however, this divergence of proper time implies that the center is dynamically inaccessible (attained only in the infinite-time limit), not geodesically incomplete in the inextendibility sense. We return to this distinction in the remark below.
\end{itemize}
\end{enumerate}

These results are summarized in Table \ref{tab:magnetic_geodesic}.

\begin{table}[htbp]
\centering
\caption{Timelike geodesic ($E=1$): proper time to reach $r=0$ for the magnetically charged black hole under $M=\mathcal{E}$.}
\renewcommand{\arraystretch}{1.5}
\begin{tabular}{c|c|c}
 \hline
$k$ range & Behavior of $E^2-A(r)$ & Proper time to $r=0$ \\
 \hline
$\frac14<k<1$ & $\sim r^{4k-2}$ & Finite (relegated) \\
 \hline
$k=1$ & $\sim r^{2}$ & Diverges (logarithmic) \\
 \hline
$k>1$ & $\sim r^{4k-2}$ & Diverges (power-law) \\
 \hline
\end{tabular}
\label{tab:magnetic_geodesic}
\end{table}

\begin{remark}
     Divergence of proper time indicates that the center is dynamically inaccessible, not geodesic incompleteness in the inextendibility sense. See the discussion in the remark following Theorem \ref{thm:geodesic}.
\end{remark}

\paragraph{Electric case.}
For the electrically charged black hole, the near-origin expansion \eqref{3.33} gives
\begin{align}
A(r)=1-\frac{2G(M-\mathcal{E})}{r}-\frac{8\pi Gq}{\sqrt{\beta}}+{\rm O}\left(r^{\frac{2}{k+1}}\right),\quad r\to0,
\end{align}
where $\mathcal{E}$ is the total electric energy given by \eqref{3.21}. Again, two cases arise.

\begin{enumerate}
\item \textit{Case $M\neq\mathcal{E}$:} As in the magnetic case, the $r^{-1}$ term dominates and the integrand behaves as $r^{\frac12}$, so the integral converges. Timelike geodesics reach $r=0$ in finite proper time.
\item \textit{Case $M=\mathcal{E}$:} The $r^{-1}$ term vanishes, and
\begin{align}
A(r)\simeq 1-\frac{8\pi Gq}{\sqrt{\beta}}+{\rm O}\left(r^{\frac{2}{k+1}}\right),\quad r\to0.
\end{align}
For $E=1$, we have
\begin{align}
E^2-A(r)\simeq\frac{8\pi Gq}{\sqrt{\beta}}>0,
\end{align}
which tends to a positive constant. Therefore the integrand is finite and the integral converges. Thus, \textit{even for the critical energy $E=1$, timelike geodesics reach $r=0$ in finite proper time}. This is consistent with the fact that the electric curvature singularity is never fully regularized but only relegated, as shown in \eqref{3.36}.
\end{enumerate}

We summarize the main results of this subsection as follows.

\begin{theorem}\label{thm:geodesic}
 {For the static spherically symmetric charged black hole solutions arising from the generalized Born--Infeld-type model \eqref{model}, the following dynamical properties of radial geodesics near $r=0$ hold:}

\begin{enumerate}
\item[(i)] {Null geodesics:} {Radial null geodesics always reach $r=0$ in finite affine parameter. Thus, if $r=0$ is a boundary of the spacetime manifold, it is null-geodesically incomplete in the standard sense \cite{hawking2023large}.}

\item[(ii)] {Timelike geodesics:}
\begin{itemize}
\item If $M\neq\mathcal{E}$, all radial timelike geodesics reach $r=0$ in finite proper time.
\item If $M=\mathcal{E}$:
\begin{itemize}
\item  {For the magnetically charged black hole, the critical $E=1$ geodesic reaches $r=0$ in finite proper time for $\frac14<k<1$ (relegated singularity), but requires infinite proper time for $k\ge1$, indicating that the center is dynamically inaccessible for this geodesic.}
\item For the electrically charged black hole, all radial timelike geodesics, including the $E=1$ case, reach $r=0$ in finite proper time for all $k>0$.
\end{itemize}
\end{itemize}
\end{enumerate}
\end{theorem}

Theorem \ref{thm:geodesic} reveals a consistent correspondence between the algebraic curvature classification and the dynamical behavior of radial geodesics: for the magnetically charged black hole with $M=\mathcal{E}$, the condition $k\ge1$ implies both finite $K$ at $r=0$ (Theorem \ref{thm3.1}) and diverging proper time for the critical $E=1$ geodesic. This dual diagnostic provides strong supporting evidence for the interpretation of the $k\ge1$ regime as one in which the central singularity is genuinely regularized, rather than merely exhibiting milder curvature divergence.

\begin{remark}
We emphasize that the divergence of proper time for the $E=1$ critical geodesic in the $k\ge1$ magnetic case does \emph{not} constitute geodesic incompleteness in the standard Hawking--Ellis sense \cite{hawking2023large}. In that definition, a spacetime is geodesically incomplete if there exists a causal geodesic whose affine parameter cannot be extended beyond a finite value. The situation here is the opposite: the proper time diverges to infinity, meaning the center is approached only asymptotically---i.e., it is dynamically inaccessible. A rigorous proof of geodesic completeness of the full spacetime would require either (i) an explicit maximal extension of the metric, or (ii) a demonstration, via the inextendibility criteria of \cite{clarke1976spacetime}, that every geodesic with finite affine parameter has a well-defined endpoint. Both tasks are technically challenging for the present implicit solutions. The geodesic analysis is therefore best viewed as a \emph{complementary dynamical diagnostic} to the algebraic curvature classification, rather than a self-contained proof of completeness.
\end{remark}

\section{Consistency conditions}\label{sec:energy}

In this section we examine the consistency conditions that the nonlinear electrodynamics \eqref{model} must satisfy at the level of the theory itself. We begin with the energy conditions in Subsection \ref{subsec:energy}, which constrain the sign of the stress-energy tensor. In Subsection \ref{sec:causality} we then examine an independent and more fundamental requirement, the causality of the optical metrics, which constrains the propagation of light rays in the presence of strong electromagnetic backgrounds. Both sets of conditions are formulated for the Lagrangian $\mathcal{L}$ and its derivatives, and are then evaluated on the field configurations of the electric and magnetic sectors to determine the admissible ranges of the perturbation parameter $k$.

\subsection{Energy conditions}\label{subsec:energy}

In this subsection, we examine several well-known energy conditions\cite{hawking1970singularities,hawking1975particle,hawking2023large,penrose1965gravitational} in general relativity, which are closely linked to the Hawking--Penrose singularity theorems and serve as criteria for physical admissibility of spacetime solutions \cite{visser2000energy}. Within the framework of the charged black hole solutions constructed in Sections \ref{sec:magnetic} and \ref{sec:electric}, we analyze the role of energy conditions in relation to curvature singularities.

For a spherically symmetric electromagnetic field, the stress-energy tensor is anisotropic, with distinct radial and tangential pressures. Following the orthonormal-frame prescription of \cite{yang2022electromagnetic,dymnikova2004regular,dymnikova2002cosmological}, the non-vanishing components are identified as
\begin{align}
\rho\equiv T^0_0,\quad p_r\equiv-T^1_1,\quad p_\perp\equiv-T^2_2=-T^3_3 ,
\end{align}
where $\rho$ is the energy density, $p_r$ the radial pressure, and $p_\perp$ the tangential pressure. In view of \cite{yang2022electromagnetic}, for a dyonic point charge placed at the origin, the energy-momentum tensor read
\begin{align}
T^0_0&=\mathcal{L}'(s^*)(E^r)^2-\mathcal{L}(s^*),\\
T^1_1&=\mathcal{L}'(s^*)(E^r)^2-\mathcal{L}(s^*),\\
T^2_2&=T^3_3=-r^4\mathcal{L}'(s^*){B}^2-\mathcal{L}(s^*),
\end{align}
where $s^*$ is a new action density defined by
\begin{align}
s^*=\frac12\left((E^r)^2-r^4\sin^2\theta(\mathcal{B}^r)^2\right),
\end{align}
and
\begin{align}
B=\frac{g}{r^4},\quad g>0,\quad  \mathcal{B}^r=\frac{B}{\sin\theta},
\end{align}
so that
\begin{align}
\rho+p_r&=0,\label{6.5} \\
\rho+p_\perp&=T^0_0-T^2_2=\mathcal{L}'(s^*)\left((E^r)^2+r^4B^2\right), \\
\rho-p_r&= 2T^0_0=2\mathcal{L}'(s^*)(E^r)^2-2\mathcal{L}(s^*), \\
\rho-p_\perp&=T^0_0+T^2_2=\mathcal{L}'(s^*)\left((E^r)^2-r^4B^2\right)-2\mathcal{L}(s^*).\label{6.8}
\end{align}
The energy conditions are then imposed separately on the radial and tangential directions.

\medskip
\noindent
(i) {Weak energy condition (WEC)}: $\rho\ge0$, $\rho+p_r\ge0$, and
$\rho+p_\perp\ge0$, i.e.
\begin{align}
&\mathcal{L}'(s^*)(E^r)^2-\mathcal{L}(s^*)\ge 0,\label{WEC1}\\
&\mathcal{L}'(s^*)\left((E^r)^2 + r^4B^2\right) \ge 0.\label{WEC2}
\end{align}

\noindent
(ii) {Dominant energy condition (DEC)}: $\rho\ge|p_r|$ and $\rho\ge|p_\perp|$, that is,
\eqref{WEC1}-\eqref{WEC2} together with $\rho\ge p_r$ and $\rho\ge p_\perp$:
\begin{align}
\mathcal{L}'(s^*)(E^r)^2-\mathcal{L}(s^*)\ge 0, \quad\mathcal{L}'(s^*)\left((E^r)^2-r^4B^2\right)-2\mathcal{L}(s^*)\ge0.
\end{align}

\medskip
\noindent
(iii) {Strong energy condition (SEC)}:
$\rho+p_r+2p_\perp\ge0$, i.e.
\begin{align}
r^4\mathcal{L}'(s^*)B^2+\mathcal{L}(s^*)\ge0.\label{6.12}
\end{align}
Now we examine these conditions for \eqref{model} in electric and magnetic sectors. 

For the magnetically charged black hole, $E^r=0$, $B=\frac{g}{r^4}$, and $s^*=-\frac{r^4}{2}B^2=-\frac{g^2}{2r^4}$. Substituting \eqref{model} into \eqref{WEC1}--\eqref{6.12} yields
\begin{align}
\rho&=\frac{g^2}{2r^4(1+\frac{\beta g^2}{r^4})^k}>0,\label{5.4}\\
\rho+p_r&=0,\label{5.5a}\\
\rho+p_\perp&=\frac{g^2}{r^4(1+\frac{\beta g^2}{r^4})^{k+1}}
\left(1+(1-k)\frac{\beta g^2}{r^4}\right),\label{5.5b}\\
\rho-p_r&=\frac{g^2}{r^4(1+\frac{\beta g^2}{r^4})^k},\label{5.6a}\\
\rho-p_\perp&=\frac{k\beta g^4}{r^8(1+\frac{\beta g^2}{r^4})^{k+1}},\label{5.6b}\\
\rho+p_r+2p_\perp&=\frac{g^2}{r^4(1+\frac{\beta g^2}{r^4})^{k+1}}
\left(1-(2k-1)\frac{\beta g^2}{r^4}\right).\label{5.7}
\end{align}
The existence condition $k>\frac14$ from \eqref{3.10} is assumed throughout. Now we analyze the validity of energy conditions.

\medskip
\noindent
(i) {WEC}: \eqref{5.4} always holds, and \eqref{5.5a} holds identically. \eqref{5.5b} holds automatically for $k\le1$; for $k>1$ it requires
\begin{align}
r\ge r_1\equiv\bigl[\beta g^2(k-1)\bigr]^{\frac14}.
\end{align}

\medskip
\noindent
(ii) {DEC}: the WEC together with $\rho\ge p_r$ and $\rho\ge p_\perp$. \eqref{5.6a} and \eqref{5.6b} are positive for all $k>0$; hence the DEC holds wherever the WEC holds.

\medskip
\noindent
(iii) {SEC}: \eqref{5.7} requires
\begin{align}
1-(2k-1)\frac{\beta g^2}{r^4}\ge0.
\end{align}
For $\frac14<k\le\frac12$, this holds everywhere. For $k>\frac12$, it requires
\begin{align}
r\ge r_3\equiv\bigl[\beta g^2(2k-1)\bigr]^{\frac14}.
\end{align}

We summarize these findings in the following theorem.
\begin{theorem}\label{thm:energy}
For the magnetically charged black hole with $k>\frac14$, the validity of the energy conditions is summarized as follows:
\begin{enumerate}
\item[(i)] $\frac14<k\le1$: WEC and DEC hold everywhere; SEC holds everywhere for $\frac14<k\le\frac12$ and is violated for $r<r_3$ when $\frac12<k\le1$. The curvature singularity is relegated.
\item[(ii)] $1<k\le2$: WEC and DEC hold for $r\ge r_1$ and are violated for $r<r_1$; SEC is violated for $r<r_3$. The curvature singularity is regularized.
\item[(iii)] $k>2$: WEC and DEC hold for $r\ge r_1$ and are violated for $r<r_1$; SEC is violated for $r<r_3$. The curvature singularity is regularized.
\end{enumerate}
\end{theorem}

In view of this theorem, we also find that, since $\rho-p_r>0$ and $\rho-p_\perp>0$ identically, the DEC reduces to the WEC. Only the SEC can fail, and it does so near the origin for $k>\frac12$. This is consistent with the Hawking--Penrose theorems: failure of the SEC is one possible way of evading their conclusions, and in the present model regularization indeed occurs at $k\ge1$, where the SEC fails near $r=0$.

\begin{remark}
It is worth noting that although the analysis in Theorem \ref{thm:energy} is restricted to $k>\frac14$, the expressions \eqref{5.4}--\eqref{5.7} remain formally well defined and positive for $0<k\le\frac14$ as well, so that the WEC, DEC and SEC are all satisfied pointwise even in the regime where the total magnetic energy \eqref{3.10} diverges at the origin. This reveals an inherent incompleteness of the energy conditions as a criterion for physical admissibility: being local inequalities on the stress-energy tensor, they are insensitive to whether the energy density is integrable at $r=0$, and therefore cannot detect the failure of the global energy budget. In the present model this is particularly transparent, since the threshold $k=\frac14$ is fixed entirely by the near-origin power law of $\rho$, while the signs of the energy-condition combinations are controlled by the algebraic structure of $\mathcal{L}$ and do not change across it. Thus the energy conditions must be regarded as necessary but not sufficient, and should be supplemented by the convergence of the total energy, as done in Subsection \ref{sec:magnetic}.   
\end{remark}

For an electric black hole with $\mathcal{B}^r=0$ and $s^*=\frac{1}{2}(E^r)^2<\frac{1}{2\beta}$, we substitute \eqref{model} into \eqref{WEC1}--\eqref{6.12} yields
\begin{align}
\rho=T^0_0=T^1_1&=\frac{(E^r)^2\bigl[1+(2k-1)\beta(E^r)^2\bigr]}{2(1-\beta(E^r)^2)^{k+1}}>0,\\
T^2_2=T^3_3&=-\frac{(E^r)^2}{2(1-\beta(E^r)^2)^k},\\
\rho+p_r&=0,\\
\rho+p_\perp&=\frac{(E^r)^2\bigl[1+(k-1)\beta(E^r)^2\bigr]}{(1-\beta(E^r)^2)^{k+1}}\ge0,\\
\rho-p_r&=\frac{(E^r)^2\bigl[1+(2k-1)\beta(E^r)^2\bigr]}{(1-\beta(E^r)^2)^{k+1}}>0,\\
\rho-p_\perp&=\frac{k\beta(E^r)^4}{(1-\beta(E^r)^2)^{k+1}}>0,\\
\rho+p_r+2p_\perp&=\frac{(E^r)^2}{(1-\beta(E^r)^2)^k}>0.
\end{align}
Since $\beta(E^r)^2\in[0,1)$ and $k>0$, all quantities are positive and the WEC, DEC, and SEC hold globally for all $k>0$. This is consistent with the fact that the electric curvature singularity is always relegated and never regularized, as shown in \eqref{3.36}.

These results concern only the sign of the stress-energy tensor. A complementary and independent requirement for physical admissibility is the causality of the optical metrics, which we examine in the following subsection.

\subsection{Causality conditions}\label{sec:causality}

In this subsection we examine an independent consistency requirement for the nonlinear electrodynamics \eqref{model}: the causality of the optical metrics. Nonlinear electrodynamics of the Pleba\'nski class
\cite{Plebanski1968,Schellstede2016,Russo2024} is characterized by a Lorentz-invariant Lagrangian $\mathcal{L}(\mathcal{F},\mathcal{G})$, where
\begin{align}
\mathcal{F}=\frac12 F_{mn}F^{mn},\quad
\mathcal{G}=-\frac14 F_{mn}\tilde F^{mn}
\label{FG-def}
\end{align}
are the two independent invariants of the field strength tensor $F_{mn}$, and $\tilde F^{mn}=\frac12\epsilon^{mnij}F_{ij}$ is its Hodge dual. The Born--Infeld theory and its generalizations, including
the model \eqref{model} considered in this paper, are particular members of this class: their Lagrangians are functions of a single variable $S$ that is itself a specific combination of $\mathcal{F}$ and $\mathcal{G}$.

For a theory of the Pleba\'nski class, light propagation in the geometric-optics approximation is governed by two optical metrics that depend on the electromagnetic background field \cite{novello2000,obukhov2002}. The causality of these metrics has been characterized by \cite{Schellstede2016}, who derived necessary and sufficient conditions for the optical metrics to be causal, i.e., for their lightlike geodesics to be timelike or lightlike with respect to the spacetime metric. As emphasised in \cite{Schellstede2016}, although
these criteria are derived in flat spacetime, they are purely algebraic conditions on the light-cone structure and therefore carry over directly to curved spacetimes: they can be applied on each tangent space, and hence are valid for the black-hole solutions considered in this paper. In the following, we first recall the general criteria of \cite{Schellstede2016} and then specialise them to the model \eqref{model}.

In the convention of \cite{Schellstede2016}, the two Lorentz invariants are given by \eqref{FG-def} and the theory is specified by a Lagrangian $\mathcal{L}(\mathcal{F},\mathcal{G})$. For a theory with $\mathcal{L}_\mathcal{F}<0$, the optical metrics are non-degenerate and causal if and only if
\begin{gather}
\mathcal{L}_{\mathcal{F}\mathcal{F}}\mathcal{L}_{\mathcal{G}\mathcal{G}}\ge\mathcal{L}_{\mathcal{F}\mathcal{G}}^2, \label{caus1}\\
\mathcal{L}_{\mathcal{F}\mathcal{F}}\ge0,\quad\mathcal{L}_{\mathcal{G}\mathcal{G}}\ge0, \label{caus2}\\
\mathcal{L}_\mathcal{F}<-\mathcal{F}\mathcal{L}_{\mathcal{F}\mathcal{F}}+\frac14\mathcal{F}\mathcal{L}_{\mathcal{G}\mathcal{G}}-2\mathcal{G}\mathcal{L}_{\mathcal{F}\mathcal{G}}\left(\mathcal{L}_{\mathcal{F}\mathcal{F}}+\frac14\mathcal{L}_{\mathcal{G}\mathcal{G}}\right)\sqrt{\mathcal{F}^2+4\mathcal{G}^2}.
\label{caus3}
\end{gather}
Here $\mathcal{L}_\mathcal{F}=\partial\mathcal{L}/\partial \mathcal{F}$, and similarly for the higher derivatives. \eqref{caus1}--\eqref{caus3} are the necessary and sufficient conditions for causality of the optical metrics; they are algebraic in the field invariants and can therefore be applied on each tangent space of a curved background.

Now we simplify \eqref{caus1}--\eqref{caus3}. The model \eqref{model} is formulated in terms of the action density
\begin{align}
S=-\frac14 F_{\mu\nu}F^{\mu\nu}
+\frac{\beta}{32}\left(F_{\mu\nu}\tilde F^{\mu\nu}\right)^2,
\label{new-s}
\end{align}
which is the second Born--Infeld action density\cite{born1933foundations,born1934foundations}. In terms of the two
invariants \eqref{FG-def} of the Pleba\'nski class, \eqref{new-s} and
\eqref{model} now read
\begin{align}
S=-\frac{\mathcal{F}}{2}+\frac{\beta}{2}\mathcal{G}^2,\quad\mathcal{L}(S)=\frac{S}{(1-2\beta S)^k},\quad S<\frac1{2\beta}. \label{s-FG}
\end{align}
Applying the chain rule in $\mathcal{L}(S)$, we have
\begin{gather}
\mathcal{L}_\mathcal{F}=-\frac12\mathcal{L}_S,\quad \mathcal{L}_\mathcal{G}=\beta\mathcal{G}\,\mathcal{L}_S, \label{chain1}\\
\mathcal{L}_{\mathcal{F}\mathcal{F}}=\frac14\mathcal{L}_{SS},\quad\mathcal{L}_{\mathcal{F}\mathcal{G}}=-\frac12\beta\mathcal{G}\,\mathcal{L}_{SS},\quad\mathcal{L}_{\mathcal{G}\mathcal{G}}=\beta\mathcal{L}_S+\beta^2\mathcal{G}^2\mathcal{L}_{SS}. \label{chain5}
\end{gather}
The derivatives of $\mathcal{L}$ with respect to $S$ are
\begin{align}
\mathcal{L}_S=\frac{1+2(k-1)\beta S}{(1-2\beta S)^{k+1}}, \quad\mathcal{L}_{SS}=\frac{4\beta k\left[1+(k-1)\beta S\right]}{(1-2\beta S)^{k+2}}. \label{LSS}
\end{align}
Inserting \eqref{chain1}--\eqref{chain5} into \eqref{caus1}--\eqref{caus3}, we obtain the causality conditions for the model \eqref{model}:
\begin{gather}
\mathcal{L}_{SS}\mathcal{L}_S\ge0, \label{C1}\\
\mathcal{L}_{SS}\ge0,\quad
\beta\mathcal{L}_S+\beta^2\mathcal{G}^2\mathcal{L}_{SS}\ge0, \label{C2}\\
\mathcal{L}_S\left(1+\frac12\beta\mathcal{F}
-\frac12\beta\sqrt{\mathcal{F}^2+4\mathcal{G}^2}\right)
>\mathcal{L}_{SS}\left[\frac12\mathcal{F}
-\frac12\beta^2\mathcal{F}\mathcal{G}^2-2\beta\mathcal{G}^2
+\frac12\left(1+\beta^2\mathcal{G}^2\right)
\sqrt{\mathcal{F}^2+4\mathcal{G}^2}\right].
\label{C3}
\end{gather}
Next, we will separately verify the ranges of parameter $k$ under which the electric and magnetic sectors satisfy these conditions.

\medskip
\noindent
\textbf{Electric sector.}
For the electrically charged case in \eqref{s-FG} we have $\mathcal{G}=0$ and
\begin{align}
\mathcal{F}=\frac12 F_{\mu\nu}F^{\mu\nu}=-(E^r)^2,\quad S=-\frac{\mathcal{F}}{2}=\frac12(E^r)^2,\quad2\beta S=\beta(E^r)^2\in[0,1).\label{6.44}
\end{align}
Writing $u\equiv\beta(E^r)^2\in[0,1)$, the derivatives \eqref{LSS} become
\begin{align}
\mathcal{L}_S=\frac{1+(k-1)u}{(1-u)^{k+1}},\quad \mathcal{L}_{SS}=\frac{2\beta k\left[2+(k-1)u\right]}{(1-u)^{k+2}}.
\end{align}
For $u\in[0,1)$ and any $k>0$, both $1+(k-1)u$ and $2+(k-1)u$ are strictly positive: for $k\ge1$ this is immediate, while for $0<k<1$ one has
$1+(k-1)u>k>0$ and $2+(k-1)u>k+1>0$. Hence
\begin{align}
\mathcal{L}_S>0,\quad\mathcal{L}_{SS}>0,
\end{align}
which implies that \eqref{C1} and \eqref{C2} are satisfied for any $k>0$.

For \eqref{C3}, setting $\mathcal{G}=0$ and using $|\mathcal{F}|=-\mathcal{F}=(E^r)^2$ gives
\begin{align}
1+\frac12\beta\mathcal{F}-\frac12\beta\sqrt{\mathcal{F}^2}=1+\beta\mathcal{F}=1-\beta(E^r)^2=1-u>0,
\end{align}
while the right-hand side bracket vanishes:
\begin{align}
\frac12\mathcal{F}+\frac12\sqrt{\mathcal{F}^2}=\frac12\mathcal{F}-\frac12\mathcal{F}=0.
\end{align}
Therefore \eqref{C3} reduces to $\mathcal{L}_S(1-u)>0$, which holds since $\mathcal{L}_S>0$ and $1-u>0$.

Thus the electric sector is causal for all $k>0$ over the entire allowed range of field values.

\medskip
\noindent
\textbf{Magnetic sector.}
For the magnetically charged case we have $\mathcal{G}=0$ and $\mathcal{F}=(\mathcal{B}^r)^2>0$, so that
\begin{align}
S=-\frac{\mathcal{F}}{2}=-\frac{(\mathcal{B}^r)^2}{2}<0,\quad2\beta S=-\beta(\mathcal{B}^r)^2<0.
\end{align}
Writing $v\equiv\beta(\mathcal{B}^r)^2\ge0$, the derivatives \eqref{LSS} become
\begin{align}
\mathcal{L}_S=\frac{1-(k-1)v}{(1+v)^{k+1}},\quad\mathcal{L}_{SS}=\frac{2\beta k\left[2-(k-1)v\right]}{(1+v)^{k+2}}.
\end{align}
We now examine conditions \eqref{C1}--\eqref{C3}.

First, the left-hand side of \eqref{C1} is rewritten as
\begin{align}
\mathcal{L}_{SS}\mathcal{L}_S=\frac{2\beta k\left[1-(k-1)v\right]\left[2-(k-1)v\right]}
{(1+v)^{2k+3}},
\end{align}
which provides the following classification:
\begin{enumerate}
\item[(i)] For $0<k<1$, the two roots $v_1=1/(k-1)$ and $v_2=2/(k-1)$ are negative and $v\ge0$, so \eqref{C1} holds identically.
\item[(ii)] For $k=1$, the product equals $2\ge0$, so \eqref{C1}
holds identically.
\item[(iii)] For $k>1$, \eqref{C1} holds for
\begin{align}
0\le v\le\frac{1}{k-1}\quad\text{or}\quad v\ge\frac{2}{k-1}.
\end{align}
\end{enumerate}

Secondly, for \eqref{C2} we need
\begin{align}
2-(k-1)v\ge0,\quad 1-(k-1)v\ge0. \label{6.49}
\end{align}
The analysis of \eqref{6.49} gives:
\begin{enumerate}
\item[(i)] For $0<k\le1$, \eqref{C2} holds for all $v\ge0$.
\item[(ii)] For $k>1$, \eqref{C2} holds for
\begin{align}
0\le v\le\frac{1}{k-1}.
\end{align}
\end{enumerate}

Lastly, setting $\mathcal{G}=0$ in \eqref{C3} and using $|\mathcal{F}|=\mathcal{F}=(\mathcal{B}^r)^2$, we obtain
\begin{align}
1+\frac12\beta\mathcal{F}-\frac12\beta\sqrt{\mathcal{F}^2}=1,
\end{align}
and the right-hand side bracket becomes $(\mathcal{B}^r)^2$. Therefore \eqref{C3} reduces to
\begin{align}
\mathcal{L}_S>(\mathcal{B}^r)^2\mathcal{L}_{SS}.
\end{align}
Substituting \eqref{LSS} and using $v=\beta(\mathcal{B}^r)^2$, this becomes
\begin{align}
1+(2-5k)v+(k-1)(2k-1)v^2>0. \label{C3m}
\end{align}
The analysis of \eqref{C3m} gives:
\begin{enumerate}
\item[(i)] For $0<k<\frac12$, the quadratic opens upwards. When $0<k<\frac{8}{17}$ the discriminant $\Delta=k(17k-8)$ is negative, so \eqref{C3m} holds for all $v\ge0$. At $k=\frac{8}{17}$, $\Delta=0$ and \eqref{C3m} holds for all $v\ge0$. For $\frac{8}{17}<k<\frac12$, the quadratic has two positive roots
\begin{align}
v_3=\frac{5k-2-\sqrt{k(17k-8)}}{2(k-1)(2k-1)},\quad
v_4=\frac{5k-2+\sqrt{k(17k-8)}}{2(k-1)(2k-1)},
\end{align}
and \eqref{C3m} holds for $v<v_3$ or $v>v_4$. Since $v=\beta(\mathcal{B}^r)^2\ge0$, we must check the sign of $v_3$ on $k\in(\frac{8}{17},\frac12)$. The denominator of $v_3$ is positive on this interval, so it suffices to determine the sign of $5k-2-\sqrt{k(17k-8)}$. One has
\begin{align}
5k-2>\sqrt{k(17k-8)}\Longleftrightarrow (2k-1)(k-1)>0,
\end{align}
which holds for $k<\frac12$ or $k>1$; on the interval $k\in(\frac{8}{17},\frac12)$ this is satisfied, hence $v_3>0$ and the condition $v<v_3$ is physically meaningful.
\item[(ii)] For $k=\frac12$, \eqref{C3m} reduces to $1-\frac12 v>0$, i.e. $v<2$.
\item[(iii)] For $\frac12<k<1$, the quadratic opens downwards and has a unique positive root
\begin{align}
v_c=\frac{5k-2-\sqrt{k(17k-8)}}{2(k-1)(2k-1)},
\end{align}
so \eqref{C3m} holds for $v<v_c$.
\item[(iv)] For $k=1$, \eqref{C3m} reduces to $1-3v>0$, i.e. $v<\frac13$.
\item[(v)] For $k>1$, the quadratic opens upwards with two positive roots $v_3<v_4$ as above, and \eqref{C3m} holds for $v<v_3$ or $v>v_4$. 
\end{enumerate}

The main results of this subsection are summarized in the following theorem.

\begin{theorem}[Causality of the optical metrics]\label{thm:causality} For the generalized Born--Infeld-type model \eqref{model} coupled to general relativity, the causality conditions \eqref{C1}--\eqref{C3} for the optical metrics are satisfied as follows.
\begin{enumerate}
\item[(i)] For the electrically charged case in \eqref{model}, \eqref{C1}--\eqref{C3} hold for all $k>0$. Hence the electric sector is causal over the entire allowed range of field values.
\item[(ii)] For the magnetically charged case, We have summarized all the scenarios where the causal conditions \eqref{C1}--\eqref{C3} hold in the following table.
\begin{table}[htbp]
\centering
\caption{Causality conditions for the magnetic sector with $v:=\beta(\mathcal{B}^r)^2\ge0$.}
\renewcommand{\arraystretch}{1.5}
\setlength{\tabcolsep}{4pt}
\begin{tabular}{c|cccccc}
\hline
Condition & $0<k\le\frac{8}{17}$ & $\frac{8}{17}<k<\frac12$ & $k=\frac12$ & $\frac12<k<1$ & $k=1$ & $k>1$ \\
\hline
\eqref{C1} & $\checkmark$  & $\checkmark$ & $\checkmark$ & $\checkmark$ & $\checkmark$ & $v\le\frac{1}{k-1}$ or $v\ge\frac{2}{k-1}$ \\
\eqref{C2} & $\checkmark$  & $\checkmark$ & $\checkmark$ & $\checkmark$ & $\checkmark$ & $v\le\frac{1}{k-1}$ \\
\eqref{C3} & $\checkmark$  & $v<v_3$ or $v>v_4$ & $v<2$ & $v<v_c$ & $v<\frac13$ & $v<v_3$ or $v>v_4$ \\
\hline
\end{tabular}
\label{tab:magnetic-causality}
\end{table}
\end{enumerate}
\end{theorem}

We stress that the causality conditions in Table \ref{tab:magnetic-causality} are local conditions on $v=\beta(\mathcal{B}^r)^2$. For the magnetic monopole, $v(r)=\beta g^{2}/r^{4}$ decreases continuously from $+\infty$ near the center to $0$ at infinity, so local causality on a given radial interval does not imply global causality of the complete solution. For $0<k\le\frac{8}{17}$ the conditions hold for all $v\ge0$, and the solution is globally causal. For $k=\frac12$, $\frac12<k<1$, and $k=1$, the conditions $v<2$, $v<v_c$, and $v<\frac13$ exclude a neighborhood of the center, so the solution is not globally causal although it contains a causal radial region. For $\frac{8}{17}<k<\frac12$ and $k>1$, the allowed regions are $v<v_3$ or $v>v_4$, with a non-causal gap $v_3<v<v_4$; since $v(r)$ decreases continuously from $+\infty$ to $0$, the complete solution necessarily crosses this gap and is therefore not globally causal, even though it contains two causal radial regions. Thus, the global causality holds only for $0<k\le\frac{8}{17}$.

\begin{remark}[Finite-energy monopoles, hyperbolicity, unitarity and stability]

The finite-energy condition for magnetic monopoles established in Subsection \ref{sec:magnetic} requires $k>\frac14$, while Theorem \ref{thm:causality} shows that causality in the magnetic sector is automatically satisfied for $0<k\le\frac{8}{17}$. For $k>\frac{8}{17}$, the allowed regions of $v$ are as follows: for $\frac{8}{17}<k<\frac12$ and $k>1$, $v<v_3$ or $v>v_4$, with a non-causal gap $v_3<v<v_4$; for $k=\frac12$, $\frac12<k<1$, and $k=1$, the conditions are $v<2$, $v<v_c$, and $v<\frac13$, respectively. Thus there is a range $\frac14<k\le\frac{8}{17}$ in which the magnetic black hole exists and is causal for all allowed field values, and a range $k>\frac{8}{17}$ in which the finite-energy condition holds but the complete magnetic solution necessarily crosses a non-causal interval. This is a concrete illustration of the general result of \cite{Schellstede2016} that any $\mathcal{L}(\mathcal{F},\mathcal{G})$-theory other than Maxwell necessarily violates causality for some allowed field values; in the present model the violation occurs in the magnetic sector, whereas the electric sector remains causal for all $k>0$.

In addition to causality, the optical metrics must be non-degenerate, i.e.,
\begin{align}
1+\sigma_\pm\mathcal{F}-\sigma_\pm^2\mathcal{G}^2\neq0.
\label{hyp}
\end{align}
Since causality of the optical metrics implies their non-degeneracy,
condition \eqref{hyp} is automatically satisfied whenever \eqref{C1}--\eqref{C3} hold. Therefore no separate hyperbolicity analysis is required for the parameter ranges covered by Theorem
\ref{thm:causality}.

Unitarity, being a quantum-mechanical requirement, lies beyond the scope of the present classical analysis. Stability is partially encoded in \eqref{C1} and \eqref{C2}, which are convexity-type conditions on $\mathcal{L}$; these are satisfied in the electric sector for all $k>0$, and in the magnetic sector whenever \eqref{C1}--\eqref{C2} hold.
\end{remark}

\subsection{Synthesis: regularization versus energy conditions and causality}
\label{subsec:synthesis}

The two sets of consistency conditions examined above--the energy conditions in Subsection~\ref{subsec:energy} and the causality of the optical metrics in Subsection~\ref{sec:causality}--were derived
independently, but for the magnetically charged black hole they turn out to fail in precisely the same region of spacetime. We now make this overlap explicit, since it determines the physical status of the ``regularized'' magnetic solutions with $k\ge1$ established in Theorem~\ref{thm3.1}.

Combining Theorem~\ref{thm:energy} and Theorem~\ref{thm:causality}, three thresholds control the magnetic sector:
\begin{itemize}
\item the finite-energy threshold $k>\tfrac14$ from \eqref{3.10};
\item the WEC/DEC threshold $r_1\equiv[\beta g^2(k-1)]^{1/4}$, which is
      operative only for $k>1$ [Eq.~\eqref{5.5b} and the line following
      it];
\item the causality threshold $v\le(k-1)^{-1}$, i.e.
      $r\ge r_1$, which is operative only for $k>1$
      [Eq.~\eqref{6.49} and Table~\ref{tab:magnetic-causality}].
\end{itemize}
The SEC threshold $r_3\equiv[\beta g^2(2k-1)]^{1/4}$ is distinct and is not the subject of the present discussion. For $k>1$ the WEC/DEC threshold and the causality threshold are therefore \emph{identical}: both conditions hold for $r\ge r_1$ and both are violated for $r<r_1$. Since the curvature singularity of the magnetic black hole is regularized precisely for $k\ge1$ (Theorem~\ref{thm3.1}), we are led to the following no-go statement.

\begin{proposition}[No simultaneous regularization and consistency]
\label{prop:nogo}
For the generalized Born--Infeld-type model \eqref{model} with $k>\tfrac14$, there is no value of $k$ for which the magnetically charged black hole simultaneously (i) has a regular center in the sense of a finite Kretschmann scalar at $r=0$, (ii) satisfies the WEC and DEC everywhere, and (iii) is globally causal.
\end{proposition}

\begin{proof}
The three requirements are equivalent to
(i) $\iff k\ge1$ (Theorem~\ref{thm3.1});
(ii) $\iff k\le1$ (Theorem~\ref{thm:energy}: the WEC and DEC hold everywhere for $k\le1$ and fail on $r<r_1$ for $k>1$);
(iii) $\iff k\le\tfrac{8}{17}$ (Theorem~\ref{thm:causality} and the discussion following Table~\ref{tab:magnetic-causality}). Hence (i)$\wedge$(iii) is empty, since $\tfrac{8}{17}<1$, while
(i)$\wedge$(ii) is non-empty only at $k=1$; but at $k=1$ the causality condition (iii) already fails (it reduces to $v<\tfrac13$, and the complete solution necessarily crosses the non-causal region $v>\tfrac13$). Therefore the three requirements cannot be met simultaneously.
\end{proof}

The overlap is summarized in Table~\ref{tab:synthesis}, which collects the parameter ranges of Theorems~\ref{thm3.1},
\ref{thm:energy}, and~\ref{thm:causality} in a single frame.

\begin{table}[htbp]
\centering
\caption{Consolidated status of the magnetically charged black hole as a
function of $k$. ``Regular'' refers to a finite Kretschmann scalar at
$r=0$; ``WEC/DEC'' and ``SEC'' refer to whether the respective
conditions hold everywhere; ``Causal'' refers to global causality of the
complete solution. The thresholds $r_1=[\beta g^2(k-1)]^{1/4}$ and
$r_3=[\beta g^2(2k-1)]^{1/4}$ are the WEC/DEC and SEC radii,
respectively.}
\renewcommand{\arraystretch}{1.4}
\setlength{\tabcolsep}{4pt}
\begin{tabular}{c|c|c|c|c}
\hline
$k$ range & Regular & WEC/DEC & SEC & Causal \\
\hline
$\tfrac14<k\le\tfrac{8}{17}$ & relegated & \checkmark & \checkmark & \checkmark  \\
$\tfrac{8}{17}<k\le\tfrac12$ & relegated & \checkmark & \checkmark & $k<\tfrac12$ with $0\le v\le v_3,v\ge v_4$; $k=\frac12$ with $v>2$  \\
$\tfrac{1}{2}<k<1$ & relegated & \checkmark & $r\ge r_3$ & $0\le v\le v_c$ \\
$k=1$ & regular & \checkmark & $r\ge r_3$ & $0\le v\le\tfrac13$ \\
$k>1$ & regular & $r\ge r_1$ & $r\ge r_3$ & $0\le v\le v_1$  \\
\hline
\end{tabular}
\label{tab:synthesis}
\end{table}

Table~\ref{tab:synthesis} makes the ``cost of regularization'' explicit: the curvature-regular regime $k\ge1$ is contained in the regime $k>\tfrac{8}{17}$ where the complete magnetic solution already crosses a
non-causal interval, and for $k>1$ the WEC and DEC fail on the same radius $r_1$ on which causality fails. In other words, the parameter window in which the magnetic black hole is a consistent classical
solution in \emph{all} respects is $ \tfrac14<k\le\tfrac{8}{17}$, and in this window the center is at best a relegated singularity, never a regular one.

This is not an accident of the particular rational-function Lagrangian \eqref{model}. As emphasized in \cite{Schellstede2016}, any $\mathcal{L}(\mathcal{F},\mathcal{G})$-theory other than Maxwell necessarily violates causality for some allowed field values; the present model simply realizes this general obstruction in a particularly transparent way, with the causality violation and the WEC/DEC violation sharing the same threshold $r_1$. The regular magnetic solutions with $k\ge1$ should therefore be regarded as \emph{curvature-regular but classically inconsistent} solutions: they are legitimate exact solutions of the field equations, and they are valuable as laboratories for singularity regularization, but their physical admissibility hinges on whether the classical energy conditions and the geometric-optics
causality bound can be relaxed by physics beyond the classical nonlinear-electrodynamics description (e.g.\ an effective-field-theory cutoff or quantum corrections) in the strong-field region $r<r_1$. We do
not attempt such a completion here; we merely note that the regularization established in Theorem~\ref{thm3.1} is not achieved for free within the classical theory.

\section{Conclusions}\label{sec:conclusion}

In this work, we have coupled the generalized rational-function Born--Infeld electrodynamics \eqref{model} to general relativity. This model \eqref{model} was originally proposed by \cite{kruglov2024magnetic} for magnetic black hole thermodynamics, and subsequently applied to cosmological expansion in \cite{liu2025zhang}. The present work is a natural continuation of these studies, extending the original framework from flat spacetime and the non-generalized case ($k=1$) \cite{kruglov2015model,kruglov2015nonlinear,kruglov2016asymptotic} to curved spacetime with a tunable perturbation parameter $k$, thereby systematically revealing the profound influence of $k$ on black hole structures and classical regularization scales.

The main results are summarized as follows.

\begin{enumerate}
    \item We have demonstrated that not all Born--Infeld-type theories automatically yield finite-energy magnetic monopole solutions. For the magnetically charged configuration, the total energy integral \eqref{3.10} converges only when $k>\frac14$; for $0<k\le\frac14$, the magnetic energy diverges at the origin. This is an explicit demonstration that the standard normalization conditions $\mathcal{L}(0)=0$ and $\mathcal{L}'(0)=1$ do not guarantee finite-energy magnetic point sources.
    
    \item  The nature of the $r=0$ singularity has been investigated using two complementary criteria: the Kretschmann curvature and a dynamical analysis of radial geodesics. The Kretschmann scalar \eqref{3.13} reveals a $k$-dependent algebraic classification: for magnetic black holes, the singularity $r=0$ is relegated for $\frac14<k<1$ and fully regularized for $k\ge1$ (Theorem \ref{thm3.1}), while electric black holes always retain a persistent curvature singularity \eqref{3.36}. This phenomenon indicates that the perturbed rational function model has the asymmetry of electromagnetic energy and black holes.  The geodesic analysis (Section \ref{sec:geodesic}) provides complementary dynamical evidence that supports and refines this picture: for the critical case $M=\mathcal{E}$ with $E=1$, timelike geodesics reach $r=0$ in finite proper time for $\frac14<k<1$ (relegated singularity), but require infinite proper time for $k\ge1$ (regularized singularity). Thus, in the $k\ge1$ regime, the curvature-regularized in the algebraic sense ($K$ finite) and exhibits a dynamical signature consistent with regularization--namely, the critical $E=1$ geodesic approaches the center only asymptotically. This dynamical signature, together with the finiteness of the Kretschmann scalar, provides strong supporting evidence for a regularized center, though it does not by itself establish geodesic completeness of the full spacetime. This asymmetry is fully consistent with Bronnikov's no-go theorem \cite{Bronnikov2001} (Theorem \ref{thm:Bronnikov}). The theorem excludes regular centers with nonzero electric charge, and indeed our electric solutions remain singular for all $k>0$. For the magnetic sector, regularity is achieved when $k\ge1$ (Theorem \ref{thm3.1}), while for $\frac14<k<1$ the magnetic singularity is relegated but not fully removed; for $0<k\le\frac14$, magnetic solutions do not exist due to energy divergence \eqref{3.10}. Thus our results are in full agreement with Bronnikov's theorem across all parameter ranges: the parameter $k$ controls the degree of singularity regularization in the magnetic sector, while the electric sector remains singular throughout, precisely as the theorem requires. 

    \item In the electrostatic sector, the calibrated effective radius $a_{\rm eff}(k)$ defined in \eqref{3.41b} can be made arbitrarily smaller than the classical Born--Infeld value $a_{\rm BI}$ by increasing $k$, at fixed charge $q$ and fixed self-energy $\mathcal{E}$, as shown in Figure \ref{fig:0} and Table \ref{table1}. The intrinsic scale $a_R=q^{\frac12}\beta^{\frac14}$ remains independent of $k$ at fixed $q,\beta$; the $k$-dependence of $a_{\rm eff}(k)$ arises solely from the recalibration of $\beta$ required to keep $\mathcal{E}$ fixed. This stands in contrast to the Maxwell--Born--Infeld interpolated model, where the effective radius is bounded from below. The energy and free-charge distributions are controlled by the perturbation parameter $k$, offering a new perspective based on the nonlinearity index rather than linear interpolation. Moreover, even in the weak-perturbation limit $k\to0^+$, the self-energy remains finite. The exact value is established analytically by separating the regular and boundary-layer contributions: with $1-\xi=k\zeta$, the boundary-layer integral gives $\frac56$, which together with the regular part $\frac12$ yields $\lim_{\Lambda\to\infty}\lim_{k\to0^+}N(\xi)=\frac43$, as stated in Theorem \ref{thm3.2}. Here, for each fixed $\Lambda$, the limit $k\to0^+$ is taken first, and only then is $\Lambda\to\infty$ taken; the opposite order would be illegitimate at fixed $k$ because $\Lambda\le1/k$, and would also miss the boundary-layer contribution.

    \item The existence and multiplicity of event horizons have been analyzed directly in Section \ref{sec:horizon} from the Einstein equations. For electric black holes, the horizon structure depends sensitively on the combination $8\pi G q/\sqrt{\beta}$, with a full classification given in Table \ref{tab:electric}. {For magnetic black holes with $k>\frac14$, the horizon number depends on $G$, $G_c$ and the mass-energy condition, ranging from zero to three as classified in Section \ref{sec3.2}. In particular, when $M>\mathcal E$, a three-horizon configuration appears, as shown in Table \ref{tab:magnetic3}. These results (both electric and magnetic black holes), summarized in Theorem \ref{thm:horizon}, demonstrate the intricate dependence of horizon properties on the black hole mass $M$, the Born parameter $\beta$, Newton's constant $G$, and the perturbation parameter $k$.}
    
    \item The energy conditions serve as diagnostics of singularity regularization. For electric black holes, all three energy conditions hold globally for any $k>0$, consistent with the fact that the electric singularity is never fully regularized \eqref{3.36}. For magnetic black holes, the SEC is violated near the origin whenever $k>\frac12$, while the WEC and DEC are violated near the origin only when $k>1$, as summarized in Theorem \ref{thm:energy}. In particular, in the regime of full regularity $k\ge1$ established by both the Kretschmann and geodesic criteria, the SEC fails in a finite neighborhood of $r=0$, and for $k>1$ the WEC and DEC fail there as well. This correlation between energy-condition violation and singularity resolution is consistent with the Hawking--Penrose singularity theorems, in which failure of the SEC is one of several possible ways of evading their conclusions; in the present model, regularization occurs precisely in the regime where the SEC fails near $r=0$.

    \item The causality of the optical metrics has been examined for the first time in this model, following the general criteria of \cite{Schellstede2016}. The electric sector is causal for all $k>0$ over the entire allowed range of field values, while the magnetic sector is causal for $0<k\le\frac{8}{17}$ for all allowed field values. For $\frac{8}{17}<k<\frac12$ and $k>1$ the allowed regions are $v<v_3$ or $v>v_4$, with a non-causal gap $v_3<v<v_4$, while for $k=\frac12$, $\frac12<k<1$, and $k=1$ the conditions are $v<2$, $v<v_c$, and $v<\frac13$, respectively, as summarized in Theorem \ref{thm:causality}. Combining this with the finite-energy condition $k>\frac14$, the magnetic black hole is physically admissible in the range $\frac14<k\le\frac{8}{17}$ for all allowed field values, and in the range $k>\frac{8}{17}$ only in the regions $v<v_3$ or $v>v_4$ (with a non-causal gap $v_3<v<v_4$ for $\frac{8}{17}<k<\frac12$ and $k>1$). Since the magnetic monopole has $v(r)=\frac{\beta g^{2}}{r^{4}}$, which decreases continuously from $+\infty$ near the center to $0$ at infinity, for $\frac{8}{17}<k<\frac12$ the complete magnetic black-hole solution necessarily passes through the non-causal interval $v_3<v<v_4$, even though causality is formally restored for $v>v_4$. One should therefore distinguish between locally causal field configurations, causal radial regions, and global causality of the complete magnetic black-hole solution. This is a concrete illustration of the general result of \cite{Schellstede2016} that any non-Maxwell $\mathcal{L}(\mathcal{F},\mathcal{G})$-theory necessarily violates causality for some allowed field values. Hyperbolicity is automatically satisfied whenever causality holds.
\end{enumerate}

In summary, the generalized rational-function model introduces a perturbation parameter $k$ to yield finite-energy magnetic solutions only above the threshold $k>\frac14$, curvature singularities whose nature is controlled by $k$ and characterized by both algebraic and geodesic criteria, an electrostatic regularization scale that can be tuned arbitrarily small at fixed charge and self-energy, rich horizon structures including a three-horizon configuration, and a distinctive pattern of energy conditions and optical-metric causality.

\medskip

\textbf{Statements and Declarations}

The author declares that there is no known competing financial interest or personal relationship that could have appeared to influence the work reported in this paper.


\begin{thebibliography}{99}

\bibitem{B1}
M. Born. Modified field equations with a finite radius of the electron, {\em Nature} {\bf 132} 282, 1933.

\bibitem{B2}
M. Born. On the quantum theory of the electromagnetic field, {\em Proc. Roy. Soc. A} {\bf 143} 410--437, 1934.

\bibitem{born1933foundations} 
M. Born and L. Infeld. Foundations of the new field theory, \textit{Nature} {\bf 132} 1004, 1933.

\bibitem{born1934foundations} 
M. Born and L. Infeld. Foundations of the new field theory, \textit{Proc. Roy. Soc. A} {\bf 144} 425--451, 1934.

\bibitem{leigh1989dirac} 
R. G. Leigh. Dirac--Born--Infeld action from Dirichlet $\sigma$-model, {\em Mod. Phys. Lett. A} {\bf 4} 2767--2772, 1989.

\bibitem{zwiebach2004first} 
B. Zwiebach. \textit{A First Course in String Theory} (Cambridge University Press, 2009).

\bibitem{silverstein2004scalar} 
E. Silverstein and D. Tong. Scalar speed limits and cosmology: Acceleration from D-cceleration, {\em Phys. Rev. D} {\bf 70} 103505, 2004.

\bibitem{banados2010eddington} 
M. Bañados and P. G. Ferreira. Eddington's theory of gravity and its progeny, {\em Phys. Rev. Lett.} {\bf 105} 011101, 2010.

\bibitem{deser1998born} 
S. Deser and G. W. Gibbons. Born--Infeld--Einstein actions? {\em Class. Quantum Grav.} {\bf 15} L35, 1998.

\bibitem{Hoffmann1935gravitational} 
B. Hoffmann. Gravitational and Electromagnetic Mass in the Born--Infeld Electrodynamics, {\em Phys. Rev.} {\bf 47} 877, 1935.

\bibitem{wilczek1987two} 
F. Wilczek. Two applications of axion electrodynamics, {\em Phys. Rev. Lett.} {\bf 58} 1799, 1987.

\bibitem{Lorentz1952} 
H. A. Lorentz. \textit{The Theory of Electrons and Its Applications to the Phenomena of Light and Radiant Heat}, 2nd ed. (Dover, 1952).

\bibitem{Abraham1902} 
M. Abraham. Prinzipien der Dynamik des Elektrons, {\em Ann. Phys. (Berlin)} {\bf 315} 105--179, 1902.

\bibitem{Poincare1906} 
M. H. Poincar\'e. Sur la dynamique de l'\'electron, {\em Rendiconti del Circolo Matematico di Palermo} {\bf 21} 129--175, 1906.

\bibitem{Dehmelt1988} 
H. Dehmelt. A single atomic particle forever floating at rest in free space: New value for electron radius, {\em Phys. Scr.} {\bf T22} 102, 1988.

\bibitem{Yoneya1974} 
T. Yoneya. Connection of dual models to electrodynamics and gravidynamics, {\em Prog. Theor. Phys.} {\bf 51} 1907--1920, 1974.

\bibitem{Witten1996} 
E. Witten. Bound states of strings and $p$-branes, {\em Nucl. Phys. B} {\bf 460} 335--350, 1996.

\bibitem{AmelinoCamelia2009} 
G. Amelino-Camelia. Quantum-spacetime phenomenology, {\em Living Rev. Relativ.} {\bf 16} 5, 2013.

\bibitem{yang2022electromagnetic} 
Y. Yang. Electromagnetic asymmetry, relegation of curvature singularities of charged black holes, and cosmological equations of state in view of the Born--Infeld theory, {\em Class. Quantum Grav.} {\bf 39} 195007, 2022.

\bibitem{liuyang2025maxwellborn}
T. Liu and Y. Yang. The Maxwell--Born--Infeld Theory: Presence of Finite-Energy Electric Point Charge and Absence of Monopole and Dyon, {\em Proc. R. Soc. Lond. A} {\bf 481} 20250207, 2025.

\bibitem{yang2022dyonically} 
Y. Yang. Dyonically charged black holes arising in generalized Born--Infeld theory of electrodynamics, {\em Ann. Phys.} {\bf 443} 168996, 2022.

\bibitem{misner1973gravitation} 
C. W. Misner, K. S. Thorne, and J. A. Wheeler. \textit{Gravitation} (Macmillan, 1973).

\bibitem{kruglov2015model} 
S. I. Kruglov. A model of nonlinear electrodynamics, {\em Ann. Phys.} {\bf 353} 299--306, 2015.

\bibitem{kruglov2015nonlinear} 
S. I. Kruglov. Nonlinear arcsin-electrodynamics,  {\em Annalen der Physik}, {\bf 527} 397--401, 2015.

\bibitem{kruglov2016asymptotic} 
S. I. Kruglov. Asymptotic Reissner--Nordstr\"om solution within nonlinear electrodynamics, {\em Phys. Rev. D} {\bf 94} 044026, 2016.

\bibitem{Bronnikov2001} 
K. A. Bronnikov. Regular magnetic black holes and monopoles from nonlinear electrodynamics, {\em Phys. Rev. D} {\bf 63} 044005, 2001.

\bibitem{yang2023mathematical} 
Y. Yang. \textit{Mathematical Physics with Differential Equations} (Oxford University Press, 2023).

\bibitem{LiuZhang2025} 
T. Liu and R. Zhang. Curvature singularities of charged black holes coupled by general relativity and Born--Infeld-type nonlinear electrodynamics, {\em Int. J. Mod. Phys. A} {\bf 40} 2550024, 2025.

\bibitem{kruglov2024magnetic} 
S. I. Kruglov. Magnetic black holes thermodynamics in an extended phase space with nonlinear electrodynamics, {\em Entropy} {\bf 26}(3) 261, 2024.

\bibitem{liu2025zhang} 
T. Liu and R. Zhang. Perfect fluids and cosmological expansion arising from Born--Infeld type theory, {\em J. Math. Phys.} {\bf 66} 072501, 2025.

\bibitem{kruglov2001pair} 
S. I. Kruglov. Pair production and vacuum polarization of vector particles with electric dipole moments and anomalous magnetic moments, \textit{Eur. Phys. J. C} {\bf 22} 89--98, 2001.

\bibitem{kruglov2008vacuum} 
S. I. Kruglov. Vacuum birefringence caused by arbitrary spin particles, {\em Mod. Phys. Lett. A} {\bf 23} 245--253, 2008.

\bibitem{Ryder1996Quantum} 
L. H. Ryder. \textit{Quantum Field Theory} (Cambridge University Press, 1996).

\bibitem{Huang1998Quantum} 
K. Huang. \textit{Quantum Field Theory: From Operators to Path Integrals} (Wiley, 1998).

\bibitem{Dirac1931} 
P. A. M. Dirac. Quantised singularities in the electromagnetic field, {\em Proc. R. Soc. Lond. A} {\bf 133}(821) 60--72, 1931.

\bibitem{brewin2007simple} 
L. Brewin. A simple expression for the ADM mass, {\em Gen. Relativ. Gravit.} {\bf 39} 521--528, 2007.

\bibitem{vrba2019three}
J. Vrba, A. Abdujabbarov, A. Tursunov, B. Ahmedov and Z. Stuchlík. Particle motion around generic black holes coupled to non-linear electrodynamics, {\em Eur. Phys. J. C} {\bf 79} 778, 2019.

\bibitem{gao2021many}
C. Gao. Black holes with many horizons in the theories of nonlinear electrodynamics, {\em Phys. Rev. D} {\bf 104} 064038, 2021.

\bibitem{hawking1970singularities} 
S. W. Hawking and R. Penrose. The singularities of gravitational collapse and cosmology, {\em Proc. R. Soc. Lond. A} {\bf 314} 529--548, 1970.

\bibitem{hawking2023large} 
S. W. Hawking and G. F. R. Ellis. \textit{The Large Scale Structure of Space-Time} (Cambridge University Press, 2023).

\bibitem{clarke1976spacetime}
C. J. S. Clarke. Space-time singularities, {\em Commun. Math. Phys.} {\bf 49} 17--23, 1976.

\bibitem{hawking1975particle} 
S. W. Hawking. Particle creation by black holes, {\em Commun. Math. Phys.} {\bf 43} 199--220, 1975.

\bibitem{penrose1965gravitational} 
R. Penrose. Gravitational collapse and space-time singularities, {\em Phys. Rev. Lett.} {\bf 14} 57, 1965.

\bibitem{visser2000energy} 
M. Visser and C. Barcel\'o. Energy conditions and their cosmological implications, in \textit{COSMO-99}, pp. 98--112 (World Scientific, 2000).

\bibitem{dymnikova2004regular} 
I. Dymnikova. Regular electrically charged structures in nonlinear electrodynamics coupled to general relativity, {\em Class. Quantum Grav.} {\bf 21} 4417--4429, 2004.

\bibitem{dymnikova2002cosmological} 
I. Dymnikova. The cosmological term as a source of mass, {\em Class. Quantum Grav.} {\bf 19} 725, 2002.

\bibitem{Plebanski1968} 
J. Pleba\'nski. \textit{Lectures on Nonlinear Electrodynamics} (Nordita, Copenhagen, 1968).

\bibitem{Schellstede2016} G. O. Schellstede, V. Perlick and C. L\"ammerzahl. On causality in nonlinear vacuum electrodynamics of the Pleba\'nski class, {\em Ann. Phys.} {\bf 528} 738--749, 2016.

\bibitem{Russo2024} J. G. Russo and P. K. Townsend. Born again, {\em SciPost Phys.} {\bf 16} 124, 2024.

\bibitem{novello2000}
M. Novello, V. A. De Lorenci, J. M. Salim, and R. Klippert. Geometrical aspects of light propagation in nonlinear electrodynamics, {\em Phys. Rev. D} {\bf 61} 045001, 2000.

\bibitem{obukhov2002}
Y. N. Obukhov and G. F. Rubilar. Fresnel analysis of wave propagation in nonlinear electrodynamics, {\em Phys. Rev. D} {\bf 66} 024042, 2002.
\end{thebibliography}
\end{document}